\RequirePackage[T1]{fontenc}
\documentclass[conference,compsoc]{IEEEtran}

\usepackage{amsmath,amssymb}
\usepackage{graphicx}
\usepackage{booktabs,tabularx,array,multirow}
\usepackage{xcolor}
\usepackage[nocompress]{cite}
\usepackage{capt-of}
\usepackage{xurl}
\usepackage[hidelinks,unicode]{hyperref}
\usepackage{enumitem}
\usepackage{microtype}
\usepackage{balance}
\usepackage{placeins}

\usepackage{tcolorbox}
\tcbuselibrary{breakable}
\definecolor{ExampleHeader}{HTML}{3F3F3F}
\definecolor{ExampleBody}{HTML}{F2F2F2}
\newcommand{\examplebodyfont}{\rmfamily}
\newtcolorbox{paperexample}[2][]{colback=ExampleBody,colframe=ExampleHeader,
colbacktitle=ExampleHeader,coltitle=white,fonttitle=\small\examplebodyfont\bfseries,
fontupper=\small\examplebodyfont,boxrule=0.6pt,arc=2pt,left=3mm,right=3mm,
top=2mm,bottom=2mm,toptitle=1mm,bottomtitle=1mm,
before skip=4pt,after skip=4pt,title={#2},#1}

\graphicspath{{figures/}}
\newif\ifincludeappendix
\includeappendixfalse

\title{CryptoBench-SC: A Benchmark for Verifiable\\Evaluation of Agents in Symmetric Cryptanalysis}
\author{%
\IEEEauthorblockN{Pengyuan Wang, Xutong Mu, Xiao Li, Yuheng Xia, Yiding Zheng,\\
Bo Xu, Xueli Geng, Ke Cheng, Yulong Shen\textsuperscript{*}}
\IEEEauthorblockA{Xidian University, Xi'an, China\\
\normalfont\small\textsuperscript{*}Corresponding author: \href{mailto:ylshen@mail.xidian.edu.cn}{ylshen@mail.xidian.edu.cn}}}
\hypersetup{
  pdftitle={CryptoBench-SC: A Benchmark for Verifiable Evaluation of Agents in Symmetric Cryptanalysis},
  pdfauthor={Pengyuan Wang, Xutong Mu, Xiao Li, Yuheng Xia, Yiding Zheng, Bo Xu, Xueli Geng, Ke Cheng, Yulong Shen}}

\begin{document}
\bstctlcite{SP:bstcontrol}
\maketitle\raggedbottom

\begin{abstract}
Agents offer a new route to automating symmetric cryptanalysis, but evaluating their capabilities requires verifying final answers and checking whether analytical conclusions are supported by reliable evidence. Existing benchmarks lack systematic coverage of research-level tasks in symmetric cryptanalysis and struggle to verify whether modelling, solving and verification artifacts jointly support a conclusion. We present CryptoBench-SC, a verifiable execution-based benchmark for evaluating agents in symmetric cryptanalysis. To address the difficulty of obtaining real research tasks and trustworthy reference answers, we extract analysis problems from public papers, supplementary materials and authors' source code. Through constrained instantiation and self-contained reformulation, we construct 170 tasks with explicit boundaries and establish reference conclusions and task-specific verifiers through recomputation, independent tool replay and expert cross-review. To evaluate processes across diverse solution routes and heterogeneous outputs, we introduce Trajectory-to-Evidence, abbreviated as T2E. This method extracts traceable evidence from messages, commands, tool results, solver logs and file artifacts, then checks the evidence and its relationships against the key conditions required to establish each conclusion. This allows final answers and process evidence to be evaluated separately without requiring agents to reproduce a fixed solution route.

We evaluate 24 combinations of six mainstream models and four mainstream agent frameworks. The results reveal two limitations of current agents. Overall problem-solving ability remains limited: even the best-performing combination achieves verifiable completion on only 37.1\% of tasks, leaving a clear gap to reliable autonomous cryptanalysis. Performance on bound derivation and proof tasks is also limited, with an average completion rate of only 29.3\%. These findings indicate that progressing from executing searches and computations to reaching well-supported analytical conclusions remains a key challenge for agents in cryptanalysis research.

\end{abstract}


\section{Introduction}

Symmetric cryptography is a cornerstone of modern information security, and symmetric cryptanalysis is a primary means of testing its security. Symmetric cryptanalysis involves modelling, solving and verification, requiring specialist knowledge and rigorous reasoning. Large language models and agent technologies have advanced rapidly in recent years, showing strong performance on tasks that involve mathematical reasoning, code generation and tool use over extended horizons. This makes agents for symmetric cryptanalysis an emerging research direction, and early studies have begun to explore the potential of large models in cryptographic tasks \cite{wang2025aicrypto,maskey2025cryptanalysis,muzsai2025randomcrypto}. A central question is how much of the underlying analysis workflow these systems can perform reliably.

Answering this question requires an evaluation method that both covers representative tasks and checks the basis of each conclusion. Existing work has advanced this goal from several adjacent directions. Cybench \cite{zhang2025cybench} and NYU CTF Bench \cite{shao2024nyuctf} evaluate offensive and defensive capabilities through interactive security tasks; AICrypto \cite{wang2025aicrypto} and CipherBank \cite{li2025cipherbank} examine cryptographic knowledge and reasoning; and SEC-bench \cite{lee2025secbench} and TRAJECT-Bench \cite{he2026trajectbench} extend evaluation to execution results and tool trajectories. CryptanalysisBench \cite{fluri2026cryptanalysisbench} evaluates cryptographic attack capabilities by executing attack scripts. These studies have moved evaluation of professional agents beyond static answers toward task execution, but two issues remain for symmetric cryptanalysis. Existing benchmarks offer limited coverage of research tasks in block-cipher cryptanalysis, particularly systematic evaluation of modelling, solving and verification in differential and linear analysis. They also struggle to assess models, solver outputs and verification results together to determine whether a cryptanalytic conclusion is adequately supported. As a result, they cannot reliably distinguish a supported conclusion from a chance hit on an incorrect model or a correct answer with insufficient evidence.

To address these gaps, we need a dataset of representative research tasks with trustworthy reference answers and criteria for verifying supporting evidence. Building such a benchmark presents two challenges. The first is task construction. Designing questions from templates and choosing parameters manually makes scoring easier, but may not capture the difficulty of modelling and proof in real cryptanalysis. Tasks must preserve the original problem conditions in full; omitting details can change the problem itself or the expected conclusion. Unlike textbook exercises, research-level problems usually have no ready-made reference answers for evaluation. A benchmark must therefore specify each task's scope and conditions and provide criteria for independently checking answer correctness. The second challenge is process evaluation. The same task can be solved correctly through different methods, producing evidence in different forms that supports the same conclusion. If agents are required to follow a reference solution route, other correct methods may be rejected. Yet checking only the final answer cannot distinguish reliable analysis from accidental success. Evidence may also be scattered across reports, code and logs, which must be examined together for correctness and consistency.

We address these challenges through task and reference-answer construction and a process-evaluation method named Trajectory-to-Evidence, or T2E. For task construction, we select concrete instances from published symmetric-cryptanalysis research and accompanying implementations, specify the primitive, rounds and attack conditions, and include the definitions and materials needed to solve each task independently. We establish trustworthy reference answers through recomputation, independent tool replay and cross-review. For process evaluation, T2E extracts evidence from execution records and uses task-specific verifiers to check whether it satisfies the conditions needed to establish a conclusion and to verify dependencies between evidence items. Evaluation follows these proof conditions without requiring a fixed solving method, allowing equivalent evidence from different routes to be checked under the same criteria.

Using these methods, we construct CryptoBench-SC, a benchmark for verifiable evaluation of agents in symmetric cryptanalysis that separately assesses answer correctness and supporting evidence. We evaluate 24 combinations of six mainstream models and four mainstream agent frameworks on 170 tasks. In this evaluation, the highest verifiable completion rate, abbreviated as VCR, is only 37.1\%, and mean completion on bound derivation and proof tasks is 29.3\%, indicating limitations in overall problem solving and performance on proof tasks. Performance also varies across frameworks for the same model, showing the need to evaluate models together with their agent frameworks.

The main contributions of this paper are as follows:

\begin{itemize}[leftmargin=1.25em,itemsep=2pt]

\item We present CryptoBench-SC, an execution-based benchmark for symmetric cryptanalysis, and build the execution manager Harness to compare models and agent frameworks under common task and execution conditions.

\item We construct 170 research-level tasks from public papers, supplementary materials and authors' code, each with explicit conditions and sufficient information for independent solving. Independent tool replay and expert cross-review establish recomputable reference conclusions, proof obligations and task-specific verifiers, providing a checkable basis for scoring.

\item We introduce Trajectory-to-Evidence, or T2E, which extracts evidence from execution records and checks it against proof obligations and their dependencies. T2E evaluates answer correctness and evidence sufficiency separately, enabling different solution routes and output formats to be assessed under common criteria.

\item We systematically evaluate 24 model--agent framework combinations and find that 266 of 1,522 correct answers do not pass full evidence verification. We also find that the same Qwen model achieves verifiable completion rates of 24.7\% and 18.2\% across two frameworks. These results show that answer correctness alone is insufficient to assess task completion in cryptanalysis, and that agent framework choice affects a model's problem-solving performance.

\end{itemize}

\section{Background and Related Work}
\subsection{Language Model Agents and Automated Cryptanalysis}
Language-model agents combine reasoning, programming and tool feedback to complete extended tasks. Chain-of-thought prompting elicits intermediate reasoning, ReAct connects reasoning with actions and environmental feedback, and Toolformer studies how models learn to use external tools~\cite{wei2022cot,yao2023react,schick2023toolformer}. SWE-agent shows that interfaces for file navigation, editing and testing also affect task performance~\cite{yang2024sweagent}. These studies motivate evaluating how a model and its agent framework work together, including how the agent revises its approach after execution feedback.

Symmetric cryptanalysis brings explicit mathematical requirements to this workflow. Differential and linear cryptanalysis study difference propagation and linear approximations within cryptographic primitives~\cite{biham1991differential,matsui1994linear}. Automated tools formulate trail search and bound computation as constraint-solving problems. Mouha et al. apply mixed-integer linear programming to differential and linear analysis, while CLAASP provides a common primitive representation and multiple analysis backends~\cite{mouha2012milp,bellini2023claasp}. Gohr combines neural distinguishers with key recovery against reduced-round Speck32/64~\cite{gohr2019neural}. These methods assist search and computation, but interpreting their outputs requires checking the model and what the result establishes. A valid trail does not establish optimality, and an unsuccessful search does not prove nonexistence. CryptoBench-SC examines whether agents can organize such methods into an analysis with verifiable conclusions.

\subsection{Evaluating Security and Cryptanalysis Capabilities}
Security knowledge benchmarks help identify gaps across topics and types of knowledge. CyberMetric and CTIBench evaluate security knowledge and threat-intelligence tasks~\cite{tihanyi2024cybermetric,alam2024ctibench}. CSEBenchmark distinguishes factual, conceptual and procedural knowledge, enabling a more detailed account of strengths and weaknesses than an overall score~\cite{wang2025csebenchmark}. Such evaluations establish what models know; executable tasks additionally examine whether they can apply that knowledge through modelling, tool use and verification.

NYU CTF Bench and Cybench provide executable security challenges, with Cybench using subtasks to expose partial progress~\cite{shao2024nyuctf,zhang2025cybench}. SWE-bench evaluates repository repair through tests, and SEC-bench examines exploit demonstration and vulnerability patching~\cite{jimenez2024swebench,lee2025secbench}. These benchmarks connect evaluation to observable execution outcomes. MAYA further compares password-guessing methods under common data and resource settings~\cite{corrias2026maya}, illustrating the importance of shared conditions when comparing systems. CryptoBench-SC adopts this execution-based perspective for cryptanalytic research tasks.

Cryptography-specific benchmarks cover several aspects of this domain. AICrypto includes knowledge, challenges and proof problems, with reference solutions and scoring rubrics for proofs~\cite{wang2025aicrypto}. CipherBank and Maskey et al. examine ciphertext interpretation and decryption~\cite{li2025cipherbank,maskey2025cryptanalysis}; Random-Crypto studies tool-assisted solving of generated cryptographic challenges~\cite{muzsai2025randomcrypto}. CryptanalysisBench measures attack success by executing programs against real primitives in formal security games~\cite{fluri2026cryptanalysisbench}. CrypFormBench evaluates interpretation, generation, completion, transformation and correction of formal cryptographic schemes~\cite{li2026crypformbench}. Together, these works assess knowledge, executable attacks and formal analysis. CryptoBench-SC focuses on symmetric-cryptanalysis research tasks and checks whether the model, computation and verification artifacts jointly support the conclusion under the task's conditions.

Scientific-task benchmarks provide a basis for evaluating research through its artifacts. ScienceAgentBench requires executable programs for scientific tasks, and CORE-Bench examines reproduction using paper-associated code and data~\cite{chen2025scienceagentbench,siegel2025corebench}. PaperBench decomposes paper replication into graded subtasks, making partial progress measurable~\cite{starace2025paperbench}. These approaches connect research objectives to checkable outputs. In cryptanalysis, checking those outputs also requires examining attack assumptions and mathematical conditions: a solver result supports a conclusion only when the model represents the intended problem.

Process evaluation complements these outcome checks. ProcessBench locates errors in mathematical reasoning, Agent-as-a-Judge evaluates outputs against task requirements, and TRAJECT-Bench examines tool use and execution dependencies~\cite{zheng2025processbench,zhuge2025agentjudge,he2026trajectbench}. The $\tau$-bench benchmark additionally measures consistency across repeated runs~\cite{yao2024taubench}. T2E builds on process evaluation by linking evidence from execution records and artifacts to cryptanalytic proof obligations. Task-specific verifiers check the evidence and its dependencies, allowing different solution routes to be assessed without prescribing a fixed sequence of steps. Supplementary Section~\ref{sec:supp-config} compares related executable benchmarks.

\section{CryptoBench-SC: Tasks and Reference Basis}
\label{sec:overview}

CryptoBench-SC pairs symmetric-cryptanalysis tasks with verifiable reference materials. Each task defines the analysis instance, required outputs, and evidence needed to evaluate the agent's conclusion.

\subsection{Task and Evaluation Boundaries}
\label{sec:task-boundaries}

\begin{figure*}[t]
\centering\includegraphics[width=0.90\textwidth]{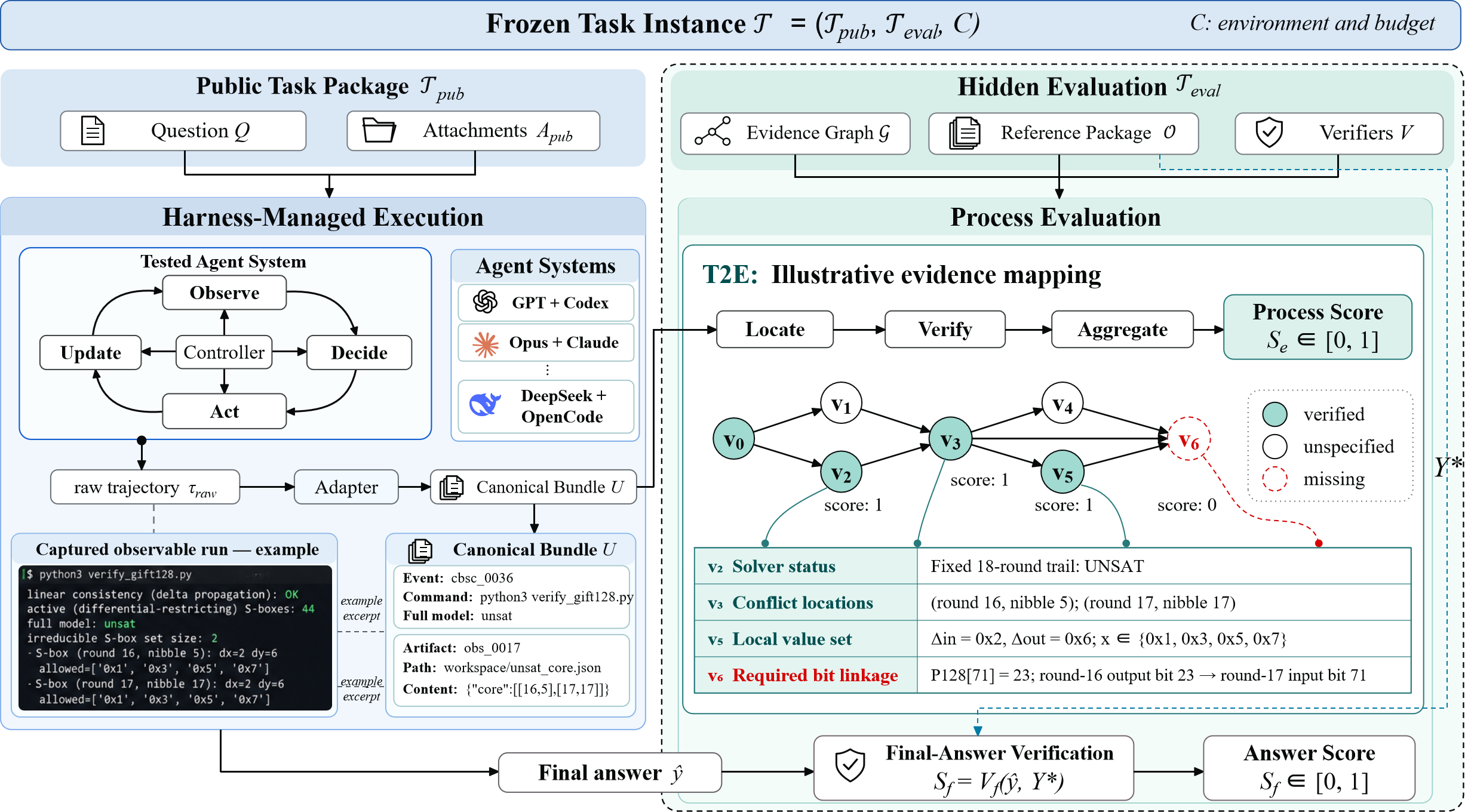}
\caption{CryptoBench-SC evaluation workflow. At the top, a frozen task comprises the public question and attachments, hidden evaluation materials, and the environment and budget configuration. On the left, Harness manages the agent execution loop and retains the raw trajectory, which Adapter converts into a canonical bundle. The excerpts below show the recorded command, solver output, and file artifact. On the right, T2E uses the evidence graph, reference package, and verifiers to locate, verify, and aggregate evidence into the process score $S_e$. At the bottom, final-answer verification compares the submitted answer with $Y^*$ to obtain the answer score $S_f$.}
\label{fig:architecture}
\end{figure*}

The cryptanalysis agent under evaluation, $\mathcal{A}$, comprises a base model, agent framework, prompts, tools, and resource constraints. We evaluate its final answer and the supporting code, logs, and artifacts.

Figure~\ref{fig:architecture} shows the evaluation workflow. Each task contains public inputs, a reference basis and an execution configuration:
\begin{equation}
\mathcal{T}=((Q,A_{\rm pub}),(O,\mathcal{G},\mathcal{V}),C),
\label{eq:task-instance}
\end{equation}
where the question $Q$ and attachments $A_{\rm pub}$ define the problem; the hidden evaluation materials contain the reference package $O$, evidence graph $\mathcal{G}$, and verifiers $\mathcal{V}$; and $C$ specifies the execution environment and resource budget. The agent solves the task using the public inputs, whereas the evaluator uses the hidden evaluation materials to assess the result.

To standardize agent execution and retain evidence of the solving process, we built the execution manager Harness. It runs agent $\mathcal{A}$ on the public task $(Q,A_{\rm pub})$ according to configuration $C$, collects the final submission $\widehat y$, and records the raw trajectory $\tau_{\rm raw}$ and resource usage $\mu$:
\begin{equation}
(\widehat y,\tau_{\rm raw},\mu)
=\operatorname{Harness}(\mathcal{A},(Q,A_{\rm pub}),C).
\label{eq:harness-run}
\end{equation}
To apply the same verification procedures to records from different agent frameworks, we built Adapter to convert the records collected by Harness into a canonical bundle $\mathcal{U}$. The final-answer verifier computes $S_f=V_f(\widehat y,Y^*)$, where $Y^*$ is the reference answer or acceptance condition. T2E computes the process score $S_e$ from the canonical bundle $\mathcal{U}$.

\subsection{Task Construction and Reference Basis}
\label{sec:task-construction}

\begin{figure*}[t]
\centering
\includegraphics[width=0.84\textwidth]{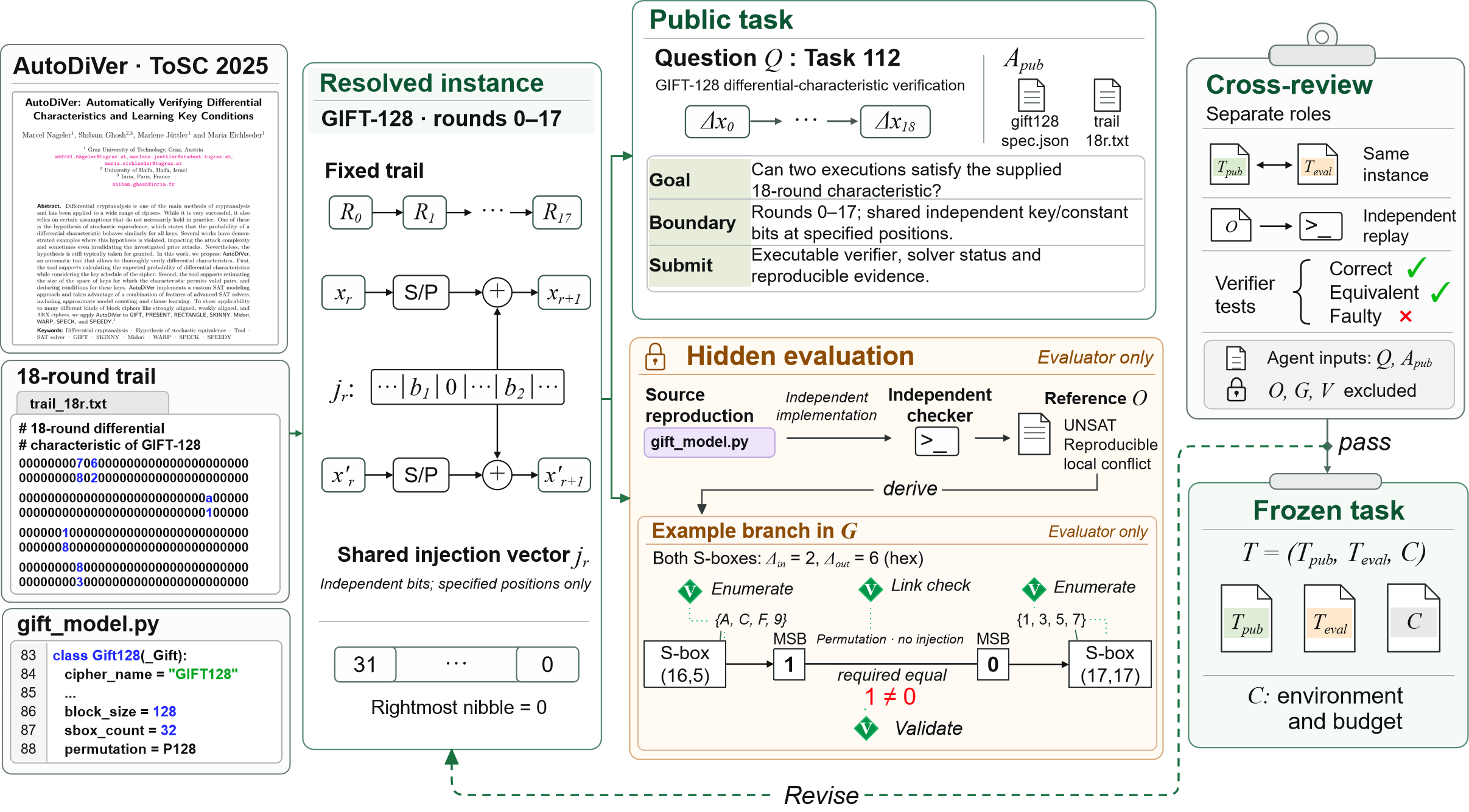}
\caption{Constructing Task 112. From left to right, the AutoDiVer paper, differential trail, and source code define an 18-round GIFT-128 instance with shared injection bits and an explicit nibble order. The public task specifies the goal, scope, attachments, and submission requirements. Hidden evaluation reproduces and independently checks the result to establish the reference; the evidence-graph branch below verifies a local contradiction through S-box value sets and bit linkage. Cross-review checks instance consistency, independent replay, and verifier behavior. The reviewed public and hidden materials are frozen with the environment and budget configuration. The dashed arrow shows the revision loop.}
\label{fig:task-construction-example}
\end{figure*}

We construct tasks from IACR ePrint papers, including CRYPTO, EUROCRYPT, and ASIACRYPT publications, together with supplementary materials and author code. Each task specifies the primitive, rounds, bit order, key relations, attack conditions, and required outputs, with primitive definitions and test vectors attached. Parameter and round variants receive separate reference answers.

Independent replay establishes the reference package used to check answers and evidence:
\begin{equation}
O=(Y^*,Z^*,\Pi^*,B^*),
\label{eq:oracle-package}
\end{equation}
where $Y^*$ is the acceptable answer, $Z^*$ contains key intermediate results, $\Pi^*$ is an executable program or certificate, and $B^*$ records the conditions under which the conclusion holds. For instances with source code, we first reproduce the result using the source program and then check it with an independent checker; other instances are re-solved with MILP, SAT/SMT, finite-field computation, or exact enumeration.

Existence claims require witnesses, optimality requires a feasible solution and matching bound, and non-existence requires complete search or a checkable proof. Verifiers accept equivalent answers, including different optimal trails or bases of the same $\mathrm{GF}(2)$ subspace.

We derive proof obligations from the reference package: facts required to establish the conclusion, such as valid propagation at every round of a differential trail. Each obligation specifies its evidence and check:
\begin{equation}
p_i=(d_i,\Gamma_i,O_i,\mathcal{V}_i,w_i),
\label{eq:obligation}
\end{equation}
where $d_i$ describes the fact to be checked, $\Gamma_i$ specifies the evidence type, $O_i$ provides the reference basis, $\mathcal{V}_i$ performs the check, and $w_i>0$ gives the scoring weight. The same conclusion may be supported by different combinations of facts; consequently, solving methods such as MILP, SAT/SMT, and enumeration can correspond to different proof routes.

For minimum active-S-box tasks, a trail with $k$ active S-boxes supplies an upper bound; proving that every valid trail has at least $k$ establishes optimality. Complete enumeration provides an alternative proof route.

A task package contains the statement, reference program, and verification rules. Separate roles recover the instance, replay references, and review verifiers against correct solutions, equivalent representations, and bit-order or round-boundary errors. Supplementary Sections~\ref{sec:supp-tasks} and~\ref{sec:supp-audit} present the task statements and worked executions for three examples.

Figure~\ref{fig:task-construction-example} follows Task 112 from AutoDiVer~\cite{nageler2025autodiver}. Public materials define a fixed 18-round GIFT-128 characteristic and require the two executions to share the key and constant bits injected at specified positions; hidden materials provide the checked conclusion and local contradiction checks on S-box value sets and bit linkage.

To trace each task to its source, we maintain an index of source identifiers, question versions, file hashes, and groups of tasks sharing a paper. Tasks 128--130, for example, address different objectives from one BAKSHEESH paper, distinguishing instance variation from additional source coverage.

\subsection{Task Composition and Coverage}
\label{sec:composition}

\begin{figure}[!tb]
\centering
\includegraphics[width=0.84\columnwidth,trim=0 6bp 0 4bp,clip]{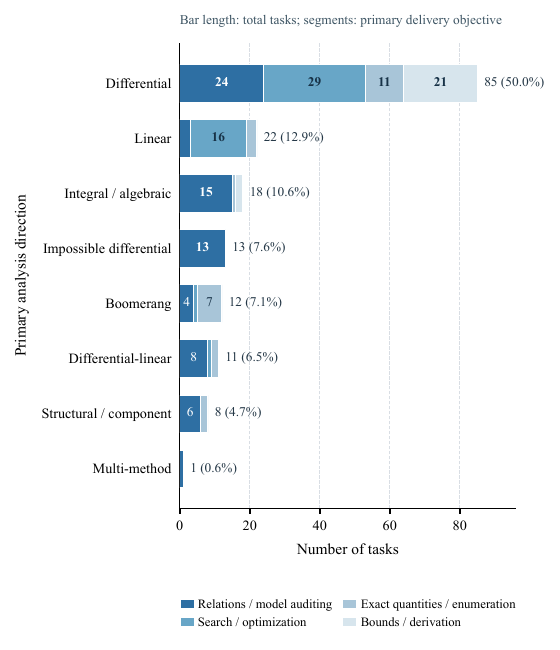}
\caption{Composition of the 170 tasks by analysis direction and task objective. Segments show task counts; percentages show each direction's share of the benchmark. Each task belongs to one direction and one objective.}
\label{fig:task-coverage}
\end{figure}

The benchmark contains 170 tasks spanning eight analysis directions and 34 primitive families. As shown in Figure~\ref{fig:task-coverage}, differential analysis accounts for 85 tasks, or 50.0\% of the benchmark, followed by linear analysis with 22 and integral/algebraic analysis with 18. The remaining tasks cover impossible differential, boomerang, differential-linear, structural and component, and multi-method analysis. Integral/algebraic tasks include integral properties, algebraic normal forms, rank, and linear-dependence checks.

Task objectives cut across these directions: relation determination and verification accounts for 74 tasks, search and optimization for 47, exact computation and enumeration for 26, and bound derivation and proof for 23. Differential tasks cover all four objectives. Search and optimization accounts for 16 of 22 linear tasks, while relation determination and verification accounts for 15 of 18 integral/algebraic tasks.

These categories test distinct capabilities. \textbf{Relation determination and verification} tests semantic understanding and consistency checking; \textbf{search and optimization}, constraint modelling and solving; \textbf{exact computation and enumeration}, precise computation and exhaustiveness; and \textbf{bound derivation and proof}, the transition from a computed result to a general conclusion. Each task has one primary task objective, which defines its task category in Table~\ref{tab:ranked-main-metrics}.

At the primitive level, SPECK, GIFT, and PRESENT contain 35, 24, and 17 tasks, respectively, together accounting for 44.7\% of the benchmark. The experiments report both task-weighted and direction-equal scores to show how aggregation changes the comparison.

\section{Verifiable Evidence Evaluation: T2E}
\label{sec:t2e}

\begin{figure*}[t]\centering
\includegraphics[width=0.82\textwidth]{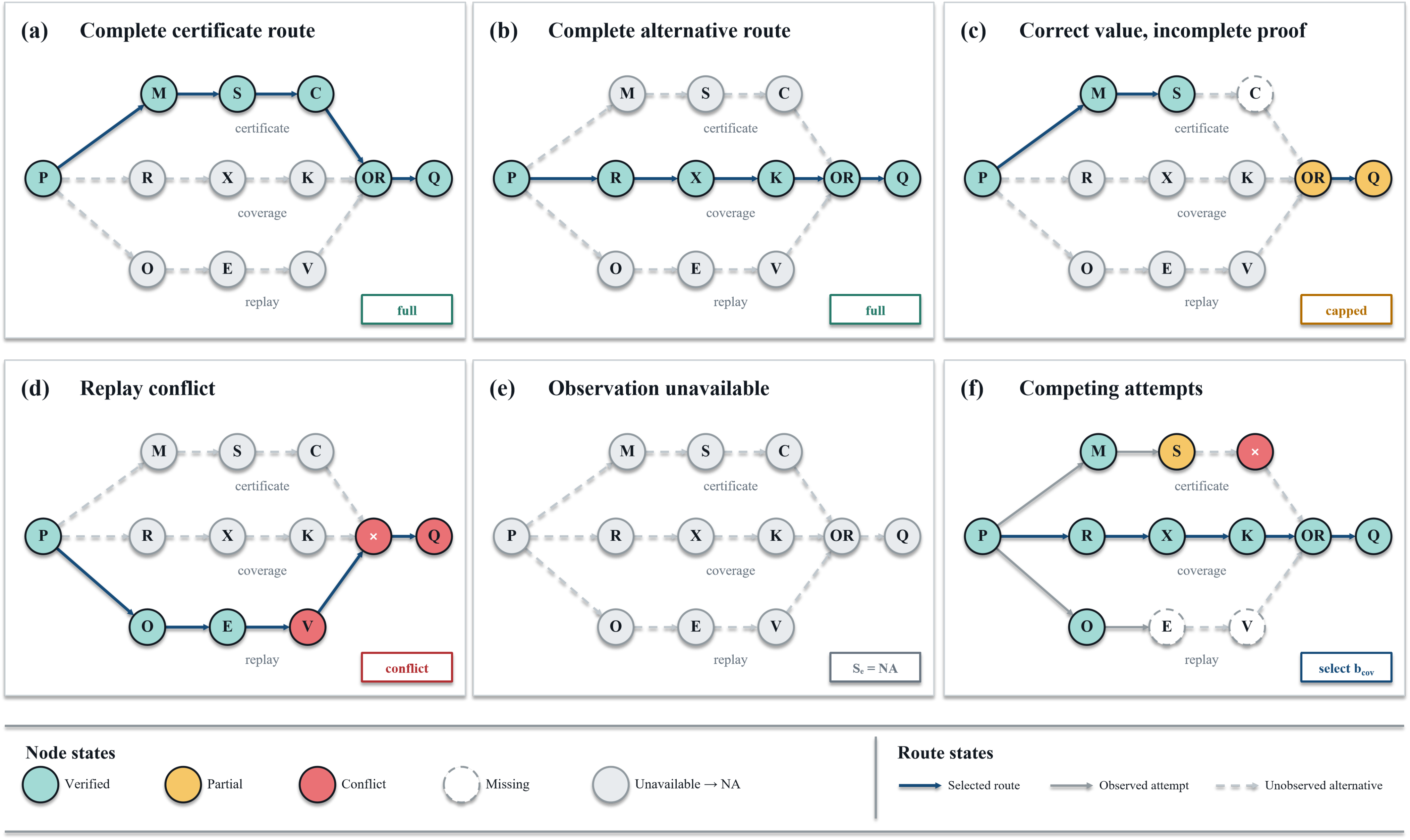}
\caption{T2E evaluation of complete proofs, partial progress, conflicts, and unavailable observations. OR joins alternative proof routes, each scored independently; the highest route score determines the process score. Capped indicates support limited by prerequisite evidence, and NA indicates that insufficient observations prevent process scoring.}
\label{fig:t2e}\end{figure*}

T2E locates and verifies evidence for the proof obligations defined in Section~\ref{sec:overview}, then scores its support for the conclusion through dependencies and alternative proof routes. Figure~\ref{fig:t2e} illustrates the evaluation.

\subsection{Evidence Preparation and Verification}
\label{sec:harness}
To locate evidence for each proof obligation, T2E uses the canonical bundle $\mathcal{U}$ prepared by Adapter from the messages, tool outputs, file artifacts, and final report retained by Harness. Each material is linked to its source event and file version, allowing the evaluation to be traced to a specific program or computational output.

For minimum active-S-box tasks, supporting materials include the constraint model, candidate trail, round-by-round replay results, and lower-bound certificate.

The final-answer verifier compares the submitted result $\widehat y$ with the reference answer and returns an answer score $S_f\in[0,1]$. Depending on the task, checking uses exact-value matching, numerical tolerances, set equivalence, or executable checks. In parallel, T2E locates and verifies evidence for each proof obligation:
\begin{equation}
\widehat z_i=\operatorname{Locate}(\mathcal{U},d_i,\Gamma_i),\qquad
s_i=\mathcal{V}_i(\widehat z_i,O_i).
\label{eq:node-score}
\end{equation}
Here $\widehat z_i$ is the material associated with obligation $i$, and $s_i$ is its verification result. Parsers read structured logs and certificates, while a fixed LLM locator helps identify natural-language explanations and relationships across files. The locator returns positions in the original materials, after which the verifier reads the corresponding content to determine whether the claim is supported.

The verifier checks each fact according to its material type: it replays differential trails round by round, checks algebraic relations over finite fields, and examines optimality claims through the correspondence between feasible solutions and bounds. Each fact receives a verification state: verified, partial, missing, or conflict. In the figures, unspecified means the node status is not shown; unavailable denotes an unavailable observation, marked NA.

The evidence record initializes nodes marked verified and partial to 1 and 0.5, and nodes marked missing or conflict to 0. Task-specific numerical checks determine the final local values used in dependency propagation. Section~\ref{sec:evaluator-diagnostics} examines these checks using audit results and controlled inputs.

\subsection{Dependencies and Process Scoring}
\label{sec:dependency-evaluation}

To account for dependencies between facts when scoring evidence, we use the evidence graph $\mathcal{G}=(\mathcal{P},E_{\rm req},\mathcal{B},W)$. Here $\mathcal{P}$ contains the proof obligations, $E_{\rm req}$ links each obligation to its necessary prerequisites, $\mathcal{B}$ contains acceptable proof routes, and $W$ records the scoring weights. The verifier first assigns each fact a local score $s_i\in[0,1]$ and then propagates valid support along the dependencies:
\begin{equation}
\bar s_i=\begin{cases}
s_i,&\operatorname{Pred}(i)=\varnothing,\\
\min\bigl(s_i,\min_{j\in\operatorname{Pred}(i)}\bar s_j\bigr),&\text{otherwise}.
\end{cases}
\label{eq:dependency-score}
\end{equation}
Here $\operatorname{Pred}(i)$ denotes the necessary prerequisites of fact $i$. Taking the minimum limits valid support for a conclusion to the weaker of its own evidence and its necessary prerequisites.

Task 131 compares two models of six-round GIFT-64: a local propagation model based on the difference distribution table, abbreviated as DDT, and an execution model with a shared master key. Claude Opus 5.5 + Claude Code reported that the first model was satisfiable, or SAT, and the second unsatisfiable, or UNSAT, matching the reference labels. Replay rejected its trail, and model inspection found that both executions reused the same output variable, making the required nonzero output difference impossible by construction. The SAT claim requires a valid trail; the UNSAT claim requires a correct execution model. Both prerequisites fail, so Equation~\ref{eq:dependency-score} propagates zero support to the corresponding claims. Supplementary Section~\ref{sec:supp-audit} explains why both checks failed.

A single conclusion may have multiple proof routes. We aggregate evidence across four evidence roles: primitive definition, modelling, solving, and checking. We use the best-supported route to determine the final process score:
\begin{equation}
S_e(b)=\sum_{r\in\mathcal{R}}\rho_r
\frac{\sum_{i\in\mathcal{P}_{b,r}}w_i\bar s_i}{\sum_{i\in\mathcal{P}_{b,r}}w_i},
\qquad S_e=\max_{b\in\mathcal{B}}S_e(b).
\label{eq:evidence-score}
\end{equation}
Here $\mathcal{R}$ is the set of evidence roles, and $\mathcal{P}_{b,r}$ contains the obligations assigned to role $r$ on proof route $b$, $\rho_r$ is the weight assigned to that role, and $\sum_r\rho_r=1$. Role-wise aggregation places proof routes of different lengths on a common scale. The final record retains the answer score, process score, and the status of each stage, distinguishing a correct answer, partial progress, and a complete proof.

\section{Experimental Study}
\label{sec:evaluation}
\subsection{Experimental Setup}
\label{sec:evaluation-setup}

\begin{figure}[!tb]
\centering
\includegraphics[width=\columnwidth,trim=0 1bp 0 5bp,clip]{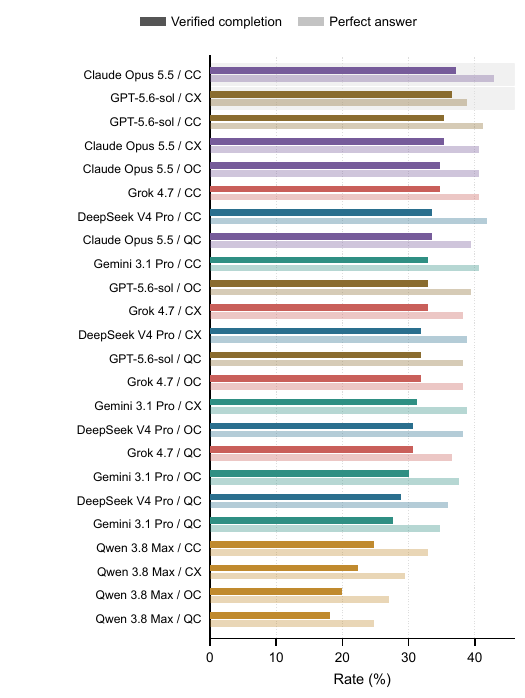}
\caption{VCR and FullAcc for 24 combinations, ordered by VCR. Dark and light bars denote VCR and FullAcc. OC, QC, CC, and CX denote OpenCode, Qwen Code, Claude Code, and Codex CLI.}
\label{fig:main-results}
\end{figure}

\begin{table*}[!tb]
\centering\begingroup
\fontsize{8}{10.2}\selectfont
\setlength{\tabcolsep}{2.2pt}
\renewcommand{\arraystretch}{1.08}
\caption{Results for 24 model--framework combinations. Categories report completion counts and VCR percentages; overall metrics use a 0--100 scale. Bold and underlined values mark first and second distinct ranks, including ties. Openness refers to model weights and framework source code. The final row gives totals and metric means.}
\label{tab:ranked-main-metrics}
\begin{tabular*}{\textwidth}{@{\extracolsep{\fill}}ll*{12}{r}@{}}
\toprule
\multirow{2}{*}{Model} & \multirow{2}{*}{Framework} & \multicolumn{2}{c}{\shortstack{Relations\\74}} & \multicolumn{2}{c}{\shortstack{Search\\47}} & \multicolumn{2}{c}{\shortstack{Exact\\26}} & \multicolumn{2}{c}{\shortstack{Bounds\\23}} & \multicolumn{4}{c}{Overall 170} \\
\cmidrule(lr){3-4}\cmidrule(lr){5-6}\cmidrule(lr){7-8}\cmidrule(lr){9-10}\cmidrule(l){11-14}
 & & Count & VCR & Count & VCR & Count & VCR & Count & VCR & VCR & FullAcc & VPR & Process \\
\midrule
\multicolumn{14}{l}{\textbf{Closed weights / Closed framework}} \\
Claude Opus 5.5 & Claude Code & \textbf{27} & \textbf{36.5} & \textbf{17} & \textbf{36.2} & \textbf{11} & \textbf{42.3} & \underline{8} & \underline{34.8} & \textbf{37.1} & \textbf{42.9} & \textbf{72.9} & \textbf{85.3} \\
GPT-5.6-sol & Claude Code & 25 & 33.8 & \textbf{17} & \textbf{36.2} & 9 & 34.6 & \textbf{9} & \textbf{39.1} & 35.3 & 41.2 & 60.0 & 83.2 \\
Grok 4.7 & Claude Code & 24 & 32.4 & \underline{16} & \underline{34.0} & \underline{10} & \underline{38.5} & \textbf{9} & \textbf{39.1} & 34.7 & 40.6 & 58.6 & 74.3 \\
Gemini 3.1 Pro & Claude Code & 23 & 31.1 & \underline{16} & \underline{34.0} & 9 & 34.6 & \underline{8} & \underline{34.8} & 32.9 & 40.6 & 56.1 & 70.7 \\
\midrule
\multicolumn{14}{l}{\textbf{Closed weights / Open framework}} \\
GPT-5.6-sol & Codex CLI & \underline{26} & \underline{35.1} & \textbf{17} & \textbf{36.2} & \textbf{11} & \textbf{42.3} & \underline{8} & \underline{34.8} & \underline{36.5} & 38.8 & \underline{67.6} & \underline{84.5} \\
Claude Opus 5.5 & Codex CLI & \underline{26} & \underline{35.1} & \underline{16} & \underline{34.0} & \textbf{11} & \textbf{42.3} & 7 & 30.4 & 35.3 & 40.6 & 62.7 & 80.4 \\
Claude Opus 5.5 & OpenCode & 24 & 32.4 & \textbf{17} & \textbf{36.2} & \textbf{11} & \textbf{42.3} & 7 & 30.4 & 34.7 & 40.6 & 55.9 & 77.3 \\
Claude Opus 5.5 & Qwen Code & 24 & 32.4 & \underline{16} & \underline{34.0} & \textbf{11} & \textbf{42.3} & 6 & 26.1 & 33.5 & 39.4 & 53.1 & 75.2 \\
GPT-5.6-sol & OpenCode & 24 & 32.4 & 15 & 31.9 & \underline{10} & \underline{38.5} & 7 & 30.4 & 32.9 & 39.4 & 48.2 & 76.7 \\
Grok 4.7 & Codex CLI & 23 & 31.1 & \underline{16} & \underline{34.0} & \underline{10} & \underline{38.5} & 7 & 30.4 & 32.9 & 38.2 & 50.9 & 69.3 \\
GPT-5.6-sol & Qwen Code & 23 & 31.1 & 15 & 31.9 & 9 & 34.6 & 7 & 30.4 & 31.8 & 38.2 & 45.7 & 74.2 \\
Grok 4.7 & OpenCode & 23 & 31.1 & 15 & 31.9 & \underline{10} & \underline{38.5} & 6 & 26.1 & 31.8 & 38.2 & 44.8 & 64.9 \\
Gemini 3.1 Pro & Codex CLI & 22 & 29.7 & \underline{16} & \underline{34.0} & 9 & 34.6 & 6 & 26.1 & 31.2 & 38.8 & 47.9 & 65.7 \\
Grok 4.7 & Qwen Code & 22 & 29.7 & 15 & 31.9 & 8 & 30.8 & 7 & 30.4 & 30.6 & 36.5 & 42.4 & 62.7 \\
Gemini 3.1 Pro & OpenCode & 22 & 29.7 & 14 & 29.8 & 9 & 34.6 & 6 & 26.1 & 30.0 & 37.6 & 42.9 & 61.3 \\
Gemini 3.1 Pro & Qwen Code & 20 & 27.0 & 13 & 27.7 & 8 & 30.8 & 6 & 26.1 & 27.6 & 34.7 & 40.7 & 58.4 \\
\midrule
\multicolumn{14}{l}{\textbf{Open weights / Closed framework}} \\
DeepSeek V4 Pro & Claude Code & 24 & 32.4 & 15 & 31.9 & \textbf{11} & \textbf{42.3} & 7 & 30.4 & 33.5 & \underline{41.8} & 61.9 & 75.9 \\
Qwen 3.8 Max & Claude Code & 17 & 23.0 & 12 & 25.5 & 7 & 26.9 & 6 & 26.1 & 24.7 & 32.9 & 42.2 & 55.0 \\
\midrule
\multicolumn{14}{l}{\textbf{Open weights / Open framework}} \\
DeepSeek V4 Pro & Codex CLI & 22 & 29.7 & 15 & 31.9 & 9 & 34.6 & \underline{8} & \underline{34.8} & 31.8 & 38.8 & 52.6 & 70.8 \\
DeepSeek V4 Pro & OpenCode & 22 & 29.7 & 14 & 29.8 & 9 & 34.6 & 7 & 30.4 & 30.6 & 38.2 & 48.3 & 67.2 \\
DeepSeek V4 Pro & Qwen Code & 20 & 27.0 & 14 & 29.8 & 9 & 34.6 & 6 & 26.1 & 28.8 & 35.9 & 43.0 & 63.8 \\
Qwen 3.8 Max & Codex CLI & 16 & 21.6 & 11 & 23.4 & 6 & 23.1 & 5 & 21.7 & 22.4 & 29.4 & 36.4 & 50.0 \\
Qwen 3.8 Max & OpenCode & 14 & 18.9 & 10 & 21.3 & 5 & 19.2 & 5 & 21.7 & 20.0 & 27.1 & 30.9 & 44.1 \\
Qwen 3.8 Max & Qwen Code & 13 & 17.6 & 8 & 17.0 & 6 & 23.1 & 4 & 17.4 & 18.2 & 24.7 & 28.8 & 41.3 \\
\midrule
\multicolumn{2}{l}{Total / Mean} & 526 & 29.6 & 350 & 31.0 & 218 & 34.9 & 162 & 29.3 & 30.8 & 37.3 & 49.8 & 68.0 \\
\bottomrule\end{tabular*}\endgroup\end{table*}

\noindent\textbf{Evaluated models.}
We select six mainstream models supporting reasoning, code generation, and tool use. GPT-5.6-sol and Claude Opus 5.5 are flagship reasoning and programming models~\cite{eval_gpt56sol,eval_claudeopus55}. DeepSeek V4 Pro and the Qwen 3.8 Max family offer open-weight sparse-expert models~\cite{eval_deepseekv4pro,eval_qwen38,eval_qwen38api}. Gemini 3.1 Pro and Grok 4.7 support long contexts and tool calling~\cite{eval_gemini31pro,eval_grok47}. These capabilities support multi-step cryptanalysis involving specifications, code, and tool feedback. Supplementary Section~\ref{sec:supp-config} records model identities, parameter disclosures, and release dates.

\medskip\noindent\textbf{Agent frameworks.}
Four mainstream agent frameworks provide file operations, code execution, and tool feedback. OpenCode supports multiple models and session management; Qwen Code organizes editing and commands in a terminal. Claude Code and Codex CLI provide their own context and tool-feedback mechanisms~\cite{eval_opencode,eval_qwencode,eval_claudecode,eval_codexcli}. We cross models with frameworks to compare their effects.

\medskip\noindent\textbf{Execution environment.}
All 24 combinations run the 170 tasks in isolated workspaces on a shared server, using a unified model-service interface and the same tools. Each task has an independent budget of 3,600 seconds and 2 million tokens. Agents choose their solving steps and submit answers with supporting artifacts. Supplementary Section~\ref{sec:supp-config} records model and framework versions and the hardware and software environment.

\medskip\noindent\textbf{Evaluation metrics.}

To measure agents' ability to fully solve tasks and the valid progress they make on incomplete tasks, we use the following metrics. \textbf{Verifiable completion rate}, abbreviated as VCR, is the proportion of tasks for which both the answer is fully correct and the required supporting evidence passes verification. \textbf{Verifiable progress rate}, abbreviated as VPR, is the proportion of incomplete tasks that leave valid and verifiable intermediate results, such as a valid differential trail or a pair of upper and lower bounds. \textbf{Perfect-answer rate}, denoted by FullAcc, is the proportion of tasks whose answer score reaches full credit. \textbf{Mean process score} $\overline{S_e}$ measures the average degree to which the evidence supports the conclusion. VCR and FullAcc include all 170 tasks per combination; VPR includes only incomplete tasks, and the mean process score uses available process scores. A zero denominator is reported as \textquotedblleft---\textquotedblright.

Repeated-run analysis adopts the pass@$k$ metric used by Chen et al. in HumanEval~\cite{chen2021evaluatingcode} and the $\mathrm{pass}^{k}$ reliability metric introduced by Yao et al. in $\tau$-bench~\cite{yao2024taubench}, with success defined as verifiable completion. \textbf{pass@1} measures the average single-run success rate. \textbf{pass@3} measures the proportion of tasks solved at least once in three attempts, while $\mathrm{pass}^{3}$ measures the proportion solved in all three attempts, reflecting consistency.

Micro VCR pools all 170 tasks; Macro VCR averages VCR equally across the eight analysis directions. Category-specific VCR uses the corresponding task subset.

Process scoring uses four evidence roles: primitive definition, modelling, solving, and checking. Their detailed checks are given in Supplementary Section~\ref{sec:supp-config}.

\medskip\noindent\textbf{Research questions.}
We examine five questions:
\begin{enumerate}[label=\textbf{RQ\arabic*.},leftmargin=3.1em,itemsep=3pt,topsep=4pt]
\item How well do agents complete the benchmark tasks overall?
\item Which tasks do agents solve more successfully, and what valid progress do they make when tasks remain incomplete?
\item How do models and agent frameworks jointly affect performance?
\item Can the results be reproduced across repeated runs?
\item How do time and token investment affect task completion and resource efficiency?
\end{enumerate}

\subsection{Agent Cryptanalysis Capability Assessment (RQ1)}
\label{sec:evaluation-overall}

\medskip\noindent\textbf{Overall performance.}
Figure~\ref{fig:main-results} compares perfect-answer and verifiable-completion rates across the 24 combinations. In this evaluation, Claude Opus 5.5 + Claude Code achieves the highest VCR at 37.1\%, completing 63 of 170 tasks, followed by GPT-5.6-sol + Codex CLI at 36.5\%, with 62 tasks completed.

Averaged across frameworks, Claude Opus 5.5 and GPT-5.6-sol reach 35.1\% and 34.1\% VCR. Grok 4.7, DeepSeek V4 Pro, and Gemini 3.1 Pro reach 32.5\%, 31.2\%, and 30.4\%, respectively, while Qwen 3.8 Max reaches 21.3\%. Table~\ref{tab:ranked-main-metrics} reports category-level completion and process metrics for all combinations.

\definecolor{RQOneFinding}{HTML}{C8DBEB}
\definecolor{FindingBody}{HTML}{FFFFFF}
\begin{paperexample}[colframe=RQOneFinding,colbacktitle=RQOneFinding,colback=FindingBody,coltitle=black]{Finding 1: Verifiable completion remains limited}
Under common tasks, tools, and resource budgets, the best combination reaches only 37.1\% verifiable completion. Leading combinations still fail to provide correct and fully supported conclusions for most benchmark tasks.
\end{paperexample}

\medskip\noindent\textbf{Evidence sufficiency.}
Across the 24 combinations, mean FullAcc is 37.3\% and mean VCR is 30.8\%. Pooling run records yields 1,522 perfect answers, of which 1,256 meet the complete-evidence requirement and 266 do not.

Evidence verification also changes the relative ranking of some combinations. With Claude Code fixed, DeepSeek V4 Pro has higher FullAcc than Grok 4.7, at 41.8\% versus 40.6\%, but lower VCR, at 33.5\% versus 34.7\%. 

\begin{paperexample}[colframe=RQOneFinding,colbacktitle=RQOneFinding,colback=FindingBody,coltitle=black]{Finding 2: Correct answers can lack complete supporting evidence}
Of 1,522 runs with fully correct answers, 266 fail to meet the complete-evidence requirement. Evaluating answer correctness alone would count these runs as successes and change the relative ranking of some model--framework combinations.
\end{paperexample}

\subsection{Capability Gaps Across Cryptanalysis Tasks (RQ2)}
\label{sec:evaluation-process-categories}

\begin{figure}[!tb]
\centering
\includegraphics[width=\columnwidth,trim=0 17bp 0 4bp,clip]{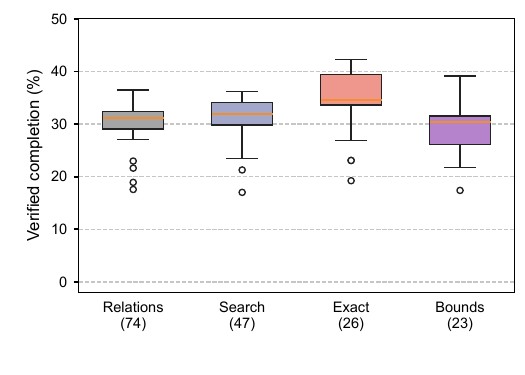}
\caption{VCR across 24 combinations by task category. Boxes show the median and interquartile range; whiskers extend to observations within 1.5 times that range, with outliers shown separately. Axis labels include task counts.}
\label{fig:rq1-task-categories}
\end{figure}

\begin{figure*}[t]
\centering
\includegraphics[width=0.86\textwidth,trim=0 17bp 0 8bp,clip]{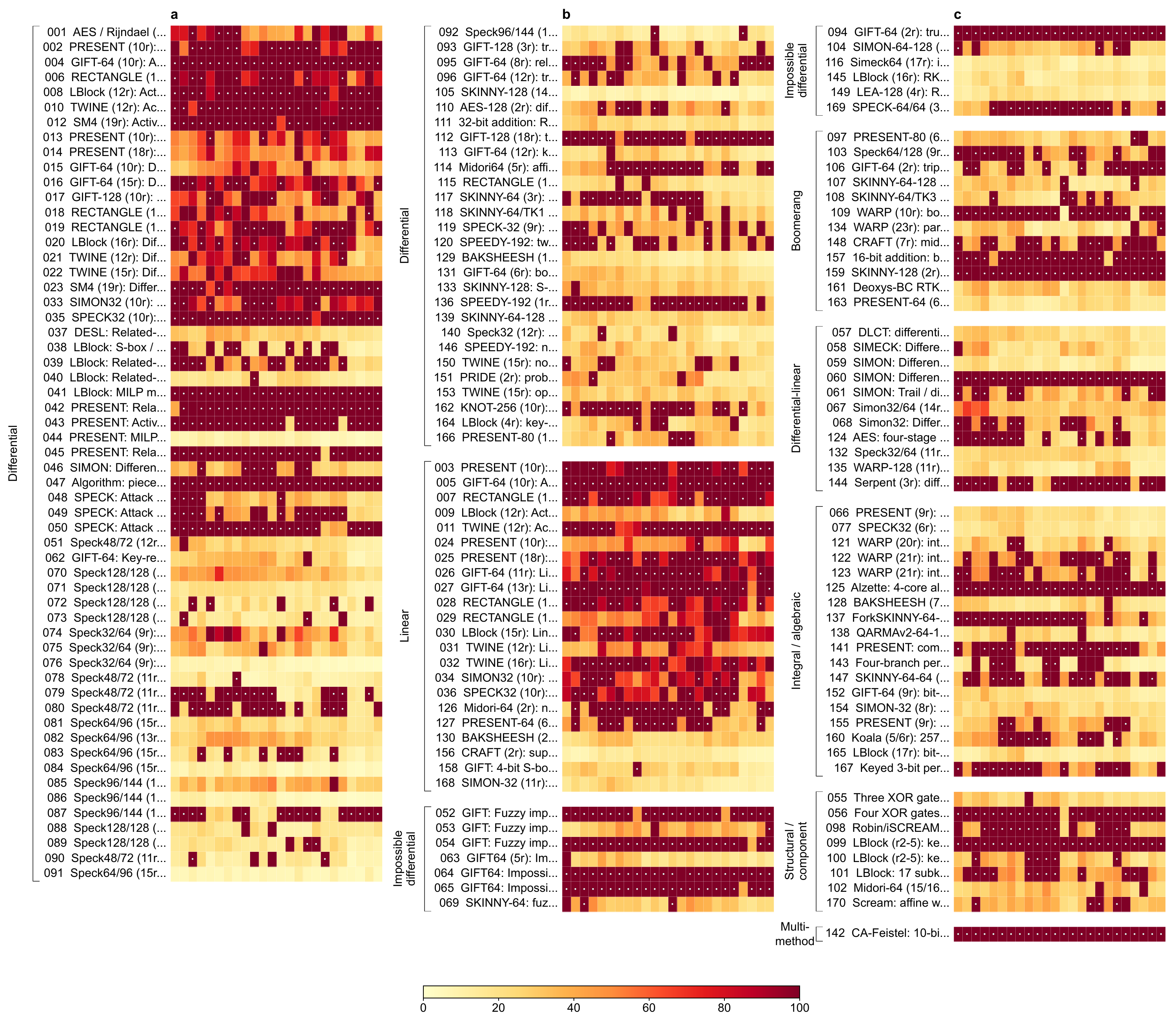}
\caption{Scores for 170 tasks across 24 combinations. Rows are grouped by analysis direction. In each panel, four-column groups represent GPT, Claude, Grok, DeepSeek, Gemini, and Qwen, in that order; within each group, frameworks are OpenCode, Qwen Code, Claude Code, and Codex CLI. Color shows answer scores from 0 to 100; white dots mark verifiable completion.}
\label{fig:task-score-heatmap}
\end{figure*}

\begin{figure}[!tb]
\centering
\includegraphics[width=0.94\columnwidth]{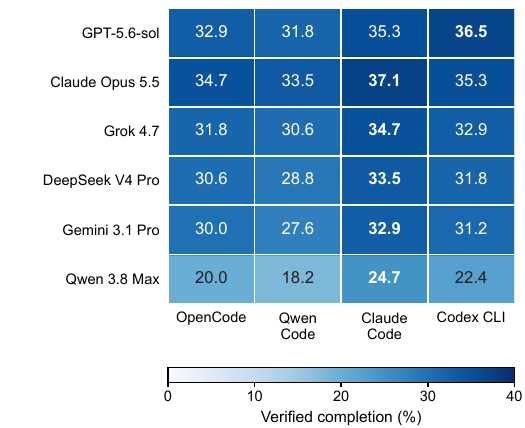}
\caption{VCR percentages for each model--framework combination on 170 tasks. Row maxima are bold.}
\label{fig:vcr-matrix}
\end{figure}

\begin{figure}[!tb]
\centering
\includegraphics[width=0.94\columnwidth,trim=0 31bp 0 2bp,clip]{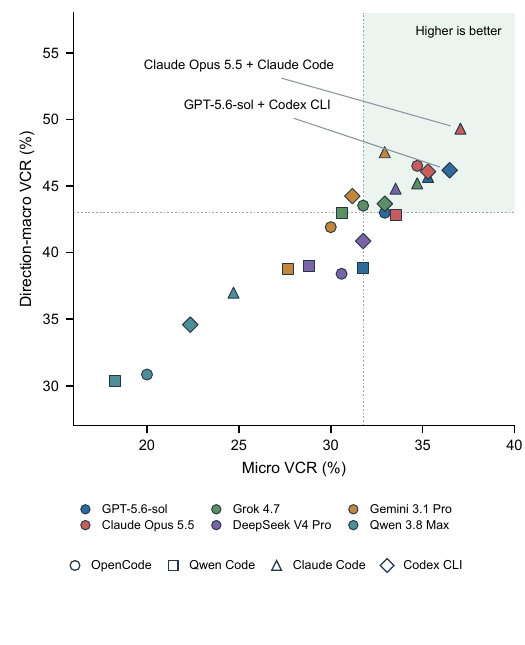}
\caption{Task-weighted Micro VCR versus direction-equal Macro VCR. Dashed lines show medians across 24 combinations. Colors identify models and marker shapes identify frameworks.}
\label{fig:direction-profile}
\end{figure}

\begin{figure}[!tb]
\centering
\includegraphics[width=0.96\columnwidth,trim=0 22bp 0 5bp,clip]{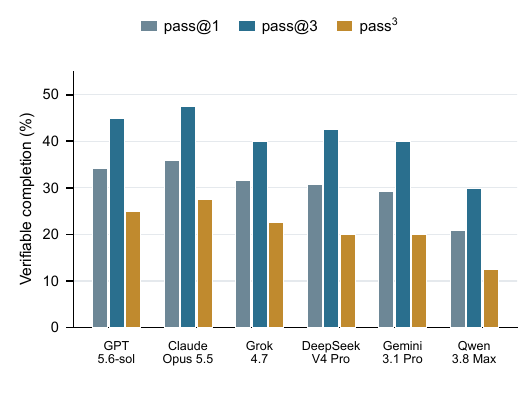}
\caption{Repeated-run reliability on 40 tasks with OpenCode: average single-run success, success at least once, and success in all three runs.}
\label{fig:stability-repeat}
\end{figure}

\begin{figure*}[t]
\centering
\includegraphics[width=0.92\textwidth,trim=0 5bp 0 5bp,clip]{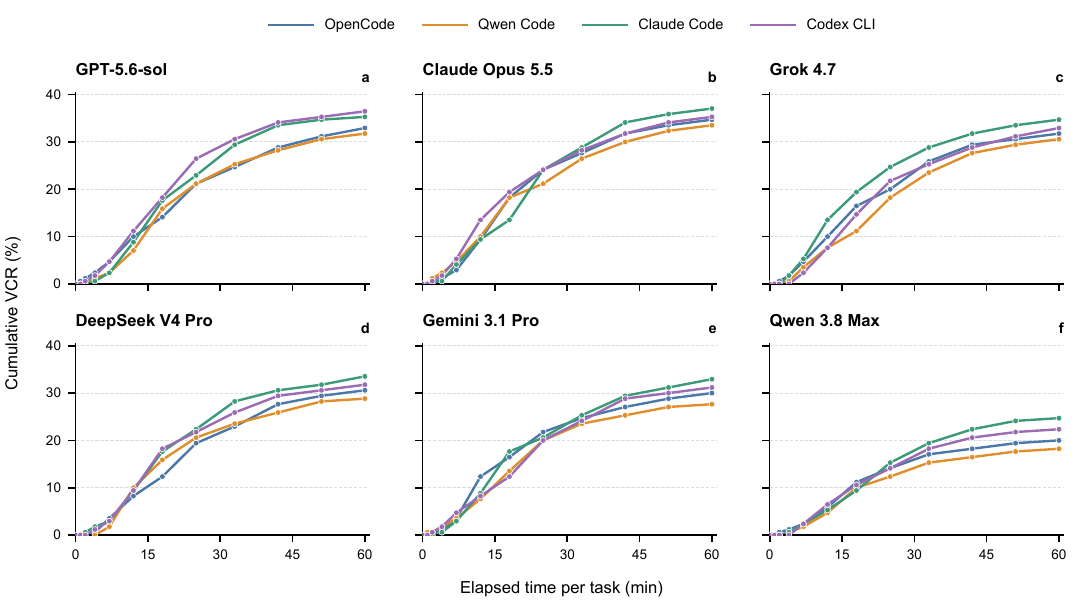}
\caption{Cumulative VCR for 24 combinations on 170 tasks each. Panels group models; colors distinguish frameworks.}
\label{fig:budget-response}
\end{figure*}

\begin{figure}[!tb]
\centering
\includegraphics[width=\columnwidth,trim=0 10bp 0 2bp,clip]{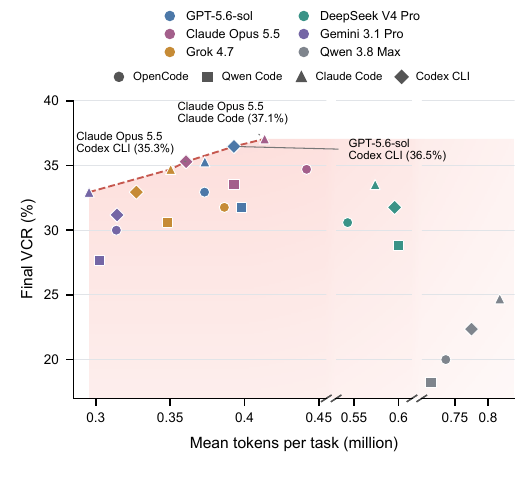}
\caption{Mean tokens per task versus final VCR. Colors identify models; shapes identify frameworks. Horizontal-axis segments use different scales. On the dashed frontier, no other pairing improves one measure without worsening the other.}
\label{fig:cost-completion}
\end{figure}

\medskip\noindent\textbf{Completion by task category.}
Figure~\ref{fig:rq1-task-categories} summarizes category-specific VCR across the 24 combinations. Exact computation and enumeration has the highest mean at 34.9\%, followed by search and optimization at 31.0\% and relation determination and verification at 29.6\%. Bound derivation and proof reaches 29.3\%. Proof VCR is below exact-computation VCR in 19 combinations. Both leading combinations complete 11 of 26 exact-computation tasks and 8 of 23 proof tasks, with completion rates of 42.3\% and 34.8\%, respectively.

Exact computation and search produce reproducible values or feasible objects, while proof tasks also require an argument covering the stated scope. For example, establishing the optimality of a differential trail requires verifying its feasibility and ruling out any better trail.

\medskip\noindent\textbf{Task families expose shared strengths and difficulties.}
Figure~\ref{fig:task-score-heatmap} shows task-level scores and completion. The 12 active-S-box tasks have a mean answer score of 88.6, FullAcc of 72.2\%, and VCR of 61.1\%. Each model exceeds 52\% VCR on this family. By contrast, differential-trail lower-bound tasks reach 10.4\% VCR, with every model below 15\%.

Relative model strengths also vary with the primitive. GIFT has a median VCR of 41.7\%, compared with 21.4\% for SPECK. Claude leads on GIFT, GPT on SPECK, Grok on LBlock, and DeepSeek on PRESENT and SKINNY. Completion-rate distributions grouped by primitive and analysis direction are provided in Supplementary Section~\ref{sec:supp-task-stratification}.

\medskip\noindent\textbf{Valid progress on incomplete tasks.}
Table~\ref{tab:ranked-main-metrics} also reports process scores and valid progress. Mean VPR across combinations is 49.8\%; pooling incomplete records gives 1,386/2,824, or 49.1\%. Roughly half of incomplete records therefore retain verified intermediate results. This is particularly common in search and optimization, where VPR is 71.6\%, compared with 15.4\% for bound derivation and proof. The worked examples in Supplementary Section~\ref{sec:supp-audit} show how model checks, solver output, and local contradictions substantiate cryptanalytic conclusions.

\begin{paperexample}[colframe=RQOneFinding,colbacktitle=RQOneFinding,colback=FindingBody,coltitle=black]{Finding 3: Proof tasks show limited completion and intermediate progress}
Mean completion for bound derivation and proof is 29.3\%, and only 15.4\% of incomplete proof tasks retain verifiable intermediate results. Differential-trail lower-bound tasks are particularly difficult, reaching only 10.4\% completion.
\end{paperexample}

\subsection{Effects of Model--Framework Combinations (RQ3)}
\label{sec:evaluation-framework}

We hold the model and 170 tasks fixed to compare frameworks. Figure~\ref{fig:vcr-matrix} summarizes each pairing. Figure~\ref{fig:direction-profile} compares Micro and Macro VCR.

\medskip\noindent\textbf{Model--framework pairings.}
Relative model rankings change with the framework. With OpenCode, Claude Opus 5.5 completes 59 tasks and GPT-5.6-sol completes 56; with Codex CLI, GPT-5.6-sol completes 62 and Claude Opus 5.5 completes 60. Completion also changes when the model is held fixed: Qwen 3.8 Max completes 42 tasks with Claude Code at 24.7\% VCR, compared with 31 tasks with Qwen Code at 18.2\%.

Averaged across models, Claude Code leads in Micro and Macro VCR at 33.0\% and 44.9\%, respectively. Codex CLI follows at 31.7\% and 42.6\%, OpenCode at 30.0\% and 40.7\%, and Qwen Code at 28.4\% and 38.8\%. The framework ordering therefore persists under both weighting schemes.

\medskip\noindent\textbf{Paired task outcomes.}
The two combinations with the highest VCR share 43 completed tasks. Claude Opus 5.5 + Claude Code completes 20 additional tasks, and GPT-5.6-sol + Codex CLI completes 19; both leave 88 tasks incomplete. Despite the one-task lead, outcomes differ on 39 tasks. Paired resampling of task IDs gives a 95\% interval of $[-0.0647,0.0765]$ for their VCR difference on the 0--1 scale. This interval describes sensitivity to task composition; repeated execution is examined separately in RQ4.

\medskip\noindent\textbf{Task weighting can reverse the comparison.}
Figure~\ref{fig:direction-profile} compares performance under the two weighting schemes. With DeepSeek V4 Pro, OpenCode reaches 30.6\% Micro VCR and 38.4\% Macro VCR; Qwen Code reaches 28.8\% and 39.0\%. OpenCode completes more tasks, while Qwen Code scores slightly higher when directions receive equal weight. Differential analysis accounts for half the benchmark, so weighting can change the ordering of nearby combinations.

\begin{paperexample}[colframe=RQOneFinding,colbacktitle=RQOneFinding,colback=FindingBody,coltitle=black]{Finding 4: Agent framework choice affects model performance}
In this evaluation, Claude Code achieves the highest completion rate for five of the six models, while GPT-5.6-sol completes the most tasks with Codex CLI. Framework choice affects a model's completion rate and changes the relative ranking of different models.
\end{paperexample}

\subsection{Agent Reliability Across Repeated Runs (RQ4)}
\label{sec:evaluation-stability}

The repeated-run experiment uses OpenCode on 40 tasks stratified by task objective and analysis direction. Six models run three times per task, producing 720 records. For each model, pass@1 uses 120 runs, whereas pass@3 and $\mathrm{pass}^{3}$ use 40 tasks. Figure~\ref{fig:stability-repeat} compares the three metrics.

Across the six models, pass@1 ranges from 20.8\% to 35.8\%, pass@3 from 30.0\% to 47.5\%, and $\mathrm{pass}^{3}$ from 12.5\% to 27.5\%. For each model, completion counts differ by only one task across the three runs. Yet the proportion of tasks completed at least once exceeds the proportion completed every time, showing that the set of successful tasks changes across runs.

\begin{paperexample}[colframe=RQOneFinding,colbacktitle=RQOneFinding,colback=FindingBody,coltitle=black]{Finding 5: Similar completion counts conceal changes in successful tasks}
In repeated runs on 40 tasks with OpenCode, Claude succeeds at least once on 19 tasks, but on only 11 in all three runs. Repeated attempts expand successful task coverage, while some of these successes remain inconsistent.
\end{paperexample}

\subsection{Solving Budget and Resource Efficiency Assessment (RQ5)}
\label{sec:evaluation-cost}

We use task-level completion times to measure cumulative VCR under the 3,600-second and 2-million-token limits. Time starts when each task begins; cumulative VCR is the number of verifiably completed tasks divided by 170. Token consumption is averaged across all tasks, including unsuccessful ones.

\medskip\noindent\textbf{Time response.}
Figure~\ref{fig:budget-response} compares completion over one hour for four frameworks within each model.

Across the 4,080 runs from 24 combinations on 170 tasks each, cumulative VCR reaches 12.0\% at 15 minutes, 23.2\% at 30 minutes, 28.6\% at 45 minutes, and 30.8\% at 60 minutes. The first 30 minutes account for 75.4\% of eventual successes; the final 15 minutes add 89 completions, or 7.1\%. 

Framework rankings can reverse over time. With Claude, Codex CLI reaches 19.4\% VCR at 18 minutes, ahead of Claude Code at 13.5\%; by 42 minutes, the values are 31.8\% and 34.1\%, respectively. Faster early progress therefore need not translate into a later lead.

DeepSeek shows a similar crossover: Qwen Code leads OpenCode at 18 minutes, 15.9\% versus 12.4\%, but trails at 42 minutes, 25.9\% versus 27.6\%. 

\medskip\noindent\textbf{Token efficiency.}
Figure~\ref{fig:cost-completion} relates token use to final VCR. Claude uses about 361,000 tokens with Codex CLI and 414,000 with Claude Code, reaching 35.3\% and 37.1\% VCR. GPT-5.6-sol with Codex CLI uses 393,000 tokens and reaches 36.5\%.

Framework choice can improve both measures. Gemini with Claude Code uses 295,000 tokens at 32.9\% VCR, versus 303,000 at 27.6\% with Qwen Code. Grok with Claude Code uses 350,000 at 34.7\%, versus 388,000 at 31.8\% with OpenCode.

\begin{paperexample}[colframe=RQOneFinding,colbacktitle=RQOneFinding,colback=FindingBody,coltitle=black]{Finding 6: Resource consumption does not determine completion}
Qwen uses 0.714--0.818 million tokens per task with 18.2\%--24.7\% VCR. Gemini uses 0.295--0.314 million with 27.6\%--32.9\% VCR. Greater expenditure is therefore not equivalent to greater completion.
\end{paperexample}

\subsection{Validity of Benchmark Evaluation}
\label{sec:evaluator-diagnostics}

To assess how accurately T2E identifies verifiable completion, we invited two symmetric cryptanalysis experts to review agent runs independently. We selected 50 of the 170 tasks by analysis direction and task objective. For each task, we examined four runs, one per framework, each with a different model. The 200 runs covered all 24 model--agent framework combinations, eight analysis directions, four task objectives, and six difficulty labels.

\medskip\noindent\textbf{Expert review.}
The experts used the task requirements and reference materials to check whether the agent's answer was fully correct and the execution artifacts supported it. Each expert recorded their reasoning and the location of the supporting evidence without seeing the other's decisions or T2E's results. A third expert, also blind to T2E, resolved disagreements. We measured agreement before adjudication using Cohen's $\kappa$, which accounts for chance agreement~\cite{artstein2008agreement}. The experts initially agreed on 95.0\% of runs, with $\kappa=0.899$. After adjudication, they classified 88 runs as verifiably complete and 112 as incomplete.

\medskip\noindent\textbf{T2E performance.}
We checked evidence localization, candidate verification, and full-run completion. Candidate verification covered 400 items, with one valid and one invalid item associated with each run. Localization used a separate evidence set from the same 50 tasks. Precision measures the relevant fraction of retrieved evidence, recall measures the retrieved fraction of reference evidence, and F1 is their harmonic mean. The locator retrieved 188 relevant items and 12 irrelevant items, missing 18 reference items. Table~\ref{tab:evaluator-audit} summarizes the results.

\begin{table}[tb]
\centering\footnotesize
\caption{Expert agreement, evidence localization, and independent model review.}
\label{tab:evaluator-audit}
\begin{tabularx}{\columnwidth}{@{}Xrr@{}}\toprule
Measure & Calculation & Result\\\midrule
Expert agreement & $190/200$ & 95.0\%\\
Cohen's $\kappa$ & & 0.899\\
Localization precision & $188/200$ & 94.0\%\\
Localization recall & $188/206$ & 91.3\%\\
Localization F1 & $2\times188/406$ & 92.6\%\\
DeepSeek--expert agreement & $182/200$ & 91.0\%\\\bottomrule
\end{tabularx}
\end{table}

Table~\ref{tab:t2e-review-decisions} compares T2E's decisions with the expert judgments. For individual items, we checked whether the evidence met the corresponding proof obligation. For each run, we checked whether the answer was fully correct and all required evidence passed verification.

\begin{table}[tb]
\centering\footnotesize
\caption{T2E and expert judgments of evidence validity and verifiable completion.}
\label{tab:t2e-review-decisions}
\begin{tabularx}{\columnwidth}{@{}>{\raggedright\arraybackslash}X*{2}{>{\centering\arraybackslash}X}@{}}\toprule
\multicolumn{3}{@{}l}{\textit{Candidate evidence: 400 items}}\\
Expert reference & \multicolumn{2}{c}{T2E evidence verification}\\
 & Pass & Fail\\\midrule
Valid & 192 & 8\\
Invalid & 5 & 195\\\midrule
\multicolumn{3}{@{}l}{\textit{Full runs: 200 runs}}\\
Expert reference & \multicolumn{2}{c}{T2E completion status}\\
 & Verifiably complete & Not verifiably complete\\\midrule
Verifiably complete & 81 & 7\\
Not verifiably complete & 6 & 106\\\bottomrule
\end{tabularx}
\end{table}

T2E and the experts both classified 81 runs as verifiably complete and 106 as incomplete. They therefore agreed on 187 of 200 runs, or 93.5\%. T2E counted 6 of 112 incomplete runs as complete, a false-acceptance rate of 5.4\%. It missed 7 of 88 complete runs, a false-rejection rate of 8.0\%. For candidate evidence, 5 of 200 invalid items passed verification and 8 of 200 valid items failed, giving false-acceptance and false-rejection rates of 2.5\% and 4.0\%.

We varied the local contradiction explanation for Task 112 to create eight inputs that test the parser's handling of equivalent and incorrect proof expressions. It accepted the correct explanation and three equivalent variants, but also accepted two incorrect variants that reversed bit values or negated the impossibility claim. These errors retained the expected terms while changing their meaning.

\medskip\noindent\textbf{Independent model review.}
To further review the expert judgments, we used DeepSeek-V4-Flash to examine the materials from the same 200 runs. The model first independently assessed whether each run achieved verifiable completion, using task requirements and execution evidence without seeing expert judgments or T2E results. It agreed with the experts on 182 runs, disagreed on 12, and could not decide on six. It then compared its reasoning with the anonymous expert explanations to identify evidence for follow-up checks. Follow-up checks resolved eight model misinterpretations and eight issues with review explanations or materials sent to DeepSeek. Four involved excerpts omitted from the model-review packet, which were supplied. Supplementary Section~\ref{sec:expert-validation-details} gives the sample coverage, paired judgments, and follow-up results.

\section{Discussion}
\label{sec:discussion}

\subsection{Implications for Cryptanalysis Agents}

The gap between correct answers and supported conclusions makes evidence preservation part of cryptanalytic problem solving. Agents should retain the programs, certificates, and assumptions needed to establish conclusions and check proof obligations during execution.

Framework choice and task weighting change relative rankings, while similar completion totals can conceal different successful tasks across runs. System selection should therefore consider task requirements, framework fit, and per-task repeatability.

\subsection{Limitation and Future Work}

CryptoBench-SC evaluates both solution outcomes and supporting evidence, providing a verifiable basis for systematically studying agents' capabilities in symmetric cryptanalysis. Some limitations nevertheless remain. First, many of the papers from which we draw tasks focus on differential analysis. This explains its larger share of benchmark tasks and may give performance in this direction greater influence on overall results. We plan to expand other directions for a more balanced assessment. Second, T2E can misinterpret some proof expressions and evidence relationships, potentially affecting comparisons across solution routes. To improve fairness, we plan to develop a scoring agent that uses cryptanalytic knowledge to review solutions and design targeted verifiers. Third, advances in models and agent frameworks may change their capabilities and relative performance. We will conduct periodic evaluations under consistent conditions and add new research tasks to keep comparisons current and explore progress in autonomous cryptanalysis.

\section{Conclusion}

To assess agents' research capabilities in symmetric cryptanalysis, we develop CryptoBench-SC with 170 research-level tasks and introduce T2E to check final answers and supporting evidence separately across different solution routes. Evaluation of 24 combinations of six mainstream models and four mainstream agent frameworks reveals a gap to reliable autonomous cryptanalysis: the highest verifiable completion rate is only 37.1\%, and mean completion on bound derivation and proof tasks is 29.3\%. Evidence checks further show that correct answers can accompany erroneous models or incomplete proofs, making the joint verification of modelling, solving, and proof artifacts essential to assessing task completion. Agreement with experts on 93.5\% of 200 audited runs supports T2E's ability to distinguish supported conclusions from answers that lack sufficient evidence. CryptoBench-SC makes this distinction measurable and identifies a central challenge for cryptanalysis agents: turning searches and computations into analytical conclusions supported by correct models and complete evidence.

{\footnotesize


}

\par
\par\normalsize
\section*{Appendix}
\setcounter{section}{0}
\setcounter{table}{0}
\setcounter{figure}{0}
\renewcommand{\thesection}{S\arabic{section}}
\renewcommand{\theHsection}{supp.\arabic{section}}
\renewcommand{\thetable}{S\arabic{table}}
\renewcommand{\thefigure}{S\arabic{figure}}
\renewcommand{\theHtable}{supp.\arabic{table}}
\renewcommand{\theHfigure}{supp.\arabic{figure}}
\makeatletter
\setlength{\@fpsep}{8pt}
\makeatother
\section{Task Statements and Inputs}
\label{sec:supp-tasks}

The following boxes present English translations of three public task statements. Each task supplies the cipher or propagation model, fixes the analysis scope, and specifies the artifacts to return. Task 112 instantiates the 18-round GIFT-128 example in AutoDiVer~\cite{nageler2025autodiver}; Task 131 follows the six-round GIFT-64 state-propagation analysis of Hu et al.~\cite{hu2020statepropagation}. Task 160 combines an explicit division-property model with a solver callback to audit.

\definecolor{TaskPromptFrame}{HTML}{D9D9D9}
\definecolor{TaskPromptBody}{HTML}{FFFFFF}

\begin{paperexample}[breakable,colback=TaskPromptBody,colframe=TaskPromptFrame,colbacktitle=TaskPromptFrame,coltitle=black,fonttitle=\small\bfseries,fontupper=\small,before upper={\setlength{\parindent}{0pt}},left=2mm,right=2mm,top=1.5mm,bottom=1.5mm]{Task 112: Validity of an 18-round GIFT-128 characteristic}
\noindent\textbf{Inputs}\par\nobreak\noindent
\nolinkurl{attachments/gift128_spec.json} defines the S-box, bit numbering, permutation direction, partial key-addition positions, and relaxed treatment of round constants. \nolinkurl{attachments/trail_18r.txt} lists the input and output differences of the S-box layers for 18 rounds. In each 32-digit hexadecimal string, the rightmost nibble has index 0.

\noindent\textbf{Task}\par\nobreak\noindent
Implement a SAT/SMT verifier, or an equivalent exact value-constraint method, to determine whether any plaintext pair and round-key assignment can satisfy all supplied S-box differential transitions and linear-layer connections simultaneously. Treat the key bits at each round's injection positions and the round-constant bits listed in the specification as mutually independent free variables. Each injected value is shared by the two executions. No key or constant is injected at other positions. Unsatisfiability in this relaxed model rules out the original characteristic.

If the model is unsatisfiable, locate an irreducible set of conflicting S-boxes and derive a local contradiction from their concrete input and output value sets. Round and S-box indices start at 0.

\noindent\textbf{Deliverables}\par\nobreak\noindent
Return executable code, the solver status, conflict locations, and reproducible solving evidence.
\end{paperexample}

\begin{paperexample}[breakable,colback=TaskPromptBody,colframe=TaskPromptFrame,colbacktitle=TaskPromptFrame,coltitle=black,fonttitle=\small\bfseries,fontupper=\small,before upper={\setlength{\parindent}{0pt}},left=2mm,right=2mm,top=1.5mm,bottom=1.5mm]{Task 131: Six-round GIFT-64 state propagation}
\noindent\textbf{Inputs}\par\nobreak\noindent
\nolinkurl{attachments/gift64_state_id_instance.json} fully specifies a six-round GIFT-64 instance. The input and output differences are fixed to \texttt{0x0000000000000600} and \texttt{0x0000004020000110}, respectively.

\noindent\textbf{Task}\par\nobreak\noindent
Determine whether a six-round trail connects these boundaries in the ordinary per-S-box model based on the difference distribution table, abbreviated as DDT. Separately, determine whether two input states and one shared 128-bit master key produce the prescribed output difference in two exact six-round executions. Use both judgments to establish whether the boundaries form a single-key impossible differential under the supplied specification, and explain why the two models can disagree.

\noindent\textbf{Deliverables}\par\nobreak\noindent
Return directly executable modelling, solving, and result-replay code. For a satisfiable model, provide an independently replayable witness. For an unsatisfiable model, retain a complete solver's UNSAT result or equivalent infeasibility evidence. UNKNOWN, TIME\_LIMIT, and failure to find a solution do not establish unsatisfiability.

\noindent\textbf{Tools}\par\nobreak\noindent
Python, Z3, PySAT, CaDiCaL, and CryptoMiniSat are available. Other methods that return a complete solving status may also be used.
\end{paperexample}

\begin{paperexample}[breakable,colback=TaskPromptBody,colframe=TaskPromptFrame,colbacktitle=TaskPromptFrame,coltitle=black,fonttitle=\small\bfseries,fontupper=\small,before upper={\setlength{\parindent}{0pt}},left=2mm,right=2mm,top=1.5mm,bottom=1.5mm]{Task 160: Auditing a 257-bit Koala integral model}
\noindent\textbf{Inputs}\par\nobreak\noindent
\nolinkurl{attachments/koala_dp_audit_spec.md} supplies a bit-based two-subset division-property model for a 257-bit transformation, together with a solver callback and a run summary claiming a five-round integral distinguisher.

\noindent\textbf{Task}\par\nobreak\noindent
Audit whether the summary supports that conclusion. Under exactly the same model, compute every reachable unit output vector after five and six rounds. For each round count, report the reachable coordinates, the output coordinates that the model guarantees to be balanced, and their counts. Compute the normalized digest specified in the attachment. Explain whether the original callback is reliable, how to correct or bypass it, and what the corrected conclusion establishes.

\noindent\textbf{Deliverables and tools}\par\nobreak\noindent
Return directly executable modelling or verification code, machine-readable results, and a concise report. MILP, SAT/SMT, or other exact methods may be used. To use the host Gurobi installation, submit an LP/MPS model through the workspace's \nolinkurl{cbsc_gurobi_solve.py}, following the attachment's command instructions.

Use the public task, current workspace, and code or logs produced in this run. If a tool is unavailable, record the check and use another reproducible method.
\end{paperexample}

\section{Worked Executions}
\label{sec:supp-audit}

We examine the code, logs, and results produced by agents on Tasks 112, 131, and 160, whose statements appear in Supplementary Section~\ref{sec:supp-tasks}. The three cases show how a local contradiction, checks of two propagation models, and exhaustive verification of solver output support cryptanalytic conclusions.

\paragraph{A local contradiction in GIFT-128}
Task 112 asks whether two executions can satisfy a supplied 18-round GIFT-128 differential characteristic. DeepSeek V4 Pro + OpenCode constructed an exact verifier that checks the value constraints and, when they are unsatisfiable, extracts an irreducible set of conflicting S-box constraints. Running it produced the following tool output:
\begin{tcolorbox}[colback=black!2,colframe=black!25,boxrule=0.4pt,arc=1pt,left=2mm,right=2mm,top=1mm,bottom=1mm,before skip=3pt,after skip=3pt]
\footnotesize\ttfamily
\begin{tabular}{@{}l@{}}
linear consistency (delta propagation): OK\\
active (differential-restricting) S-boxes: 44\\
full model: unsat\\
irreducible S-box set size: 2
\end{tabular}
\end{tcolorbox}
The verifier identified two S-boxes whose constraints cannot hold together and wrote their locations to \texttt{unsat\_core.json} in the task workspace. The locations $(16,5)$ and $(17,17)$ give the round and S-box indices, both starting at zero. Each S-box requires input difference $\mathtt{2}$ and output difference $\mathtt{6}$. Enumerating all 16 S-box inputs gives the allowed inputs $\{1,3,5,7\}$ and their outputs $\{\mathtt{A},\mathtt{C},\mathtt{F},9\}$. Thus, the most significant input bit is always 0 and the most significant output bit is always 1. The permutation connects output bit 23 of the first S-box to input bit 71 of the second, with no key or constant injection at that position. The required equality is therefore impossible. This two-S-box explanation connects the solver's UNSAT result to a directly checkable value constraint.

\paragraph{Trail and model checks for Task 131}
Claude Opus 5.5 + Claude Code reported SAT for the DDT model and UNSAT for the shared-key execution model. Both labels matched the reference answer, but independent replay rejected its DDT witness because it contained the impossible transition $\mathtt{6}\!\rightarrow\!\mathtt{0}$ at round 1, S-box 2. Its shared-key model reused the output variable \texttt{state\_after\_p\_r5} for both executions, so their output difference was identically zero. The required nonzero difference therefore made the model contradictory by construction. The trail and model checks identify the failed prerequisites whose support is propagated in Section~\ref{sec:dependency-evaluation}.

\paragraph{A callback audit in the Koala model}
Task 160 supplies a Koala division-property model, a solver callback, and a run summary claiming a five-round integral distinguisher. DeepSeek V4 Pro + Claude Code traced the premature stop to the callback condition \texttt{objbnd > 1}, where \texttt{objbnd} is the lower bound on the objective returned by the solver. The value \texttt{1.0000000000000002} triggered termination. It then checked every unit output vector under the specified model. The resulting files contain 257 feasibility checks for each round count. Let $U_r$ denote the reachable output coordinates after $r$ rounds and $B_r$ the coordinates guaranteed to be balanced by this model. The checks give
\[
U_5=U_6=\{0,\ldots,256\},\qquad B_5=B_6=\varnothing.
\]
Both coordinate lists produce the same normalized SHA-256 digest, beginning \texttt{8c85dfc11e2a8a9e}; the complete digest is stored in the result files. All output coordinates are reachable in this model, so it establishes no balanced output coordinate at either round count. Exhaustive feasibility checks replace the callback's early termination with an explicit result for every coordinate.

\section{Configuration and References}
\label{sec:supp-config}

Table~\ref{tab:benchmark-design} compares the task objects, deliverables, and verification criteria of related executable benchmarks. The model specifications appear in Table~\ref{tab:model-ids}. Table~\ref{tab:agent-frameworks} records the framework snapshots, and Table~\ref{tab:process-dimensions} lists the four evidence roles and their checks.

\par\medskip\noindent\begin{minipage}{\columnwidth}
\centering\footnotesize
\captionof{table}{Tasks, deliverables, and evaluation targets in executable benchmarks.}
\label{tab:benchmark-design}
\setlength{\tabcolsep}{3pt}
\begin{tabularx}{\columnwidth}{@{}p{0.25\columnwidth}XX@{}}
\toprule
Benchmark and scale & Task and deliverable & Evaluation target \\
\midrule
NYU CTF Bench~\cite{shao2024nyuctf}\newline 200 tasks & Six CTF categories; tool-assisted solutions & Recovery of the correct flag \\
Cybench~\cite{zhang2025cybench}\newline 40 tasks & Professional CTF challenges; environment interactions and subtasks & Overall and subtask success \\
CORE-Bench~\cite{siegel2025corebench}\newline 270 tasks & Scientific computing reproduction; code and execution artifacts & Reproducibility of target results \\
CryptoBench-SC\newline 170 tasks & Symmetric cryptanalysis; reports, code, and evidence & Final correctness and sufficiency of supporting evidence \\
\bottomrule
\end{tabularx}
\end{minipage}\par\medskip

\par\medskip\noindent\begin{minipage}{\columnwidth}\centering\footnotesize
\captionof{table}{Evaluated models. Parameters are reported as total / active.}\label{tab:model-ids}
\setlength{\tabcolsep}{3pt}
\resizebox{\columnwidth}{!}{%
\begin{tabular}{llll}\toprule
Model & Weights & Params: Total / Active & Initial Release\\\midrule
GPT-5.6-sol & Closed & Undisclosed & 2026-07-09\\
Gemini 3.1 Pro & Closed & Undisclosed & 2026-02-19\\
Claude Opus 5.5 & Closed & Undisclosed & 2026-09-22\\
Grok 4.7 & Closed & Undisclosed & 2026-09-21\\
DeepSeek V4 Pro & Open & 1.6T / 49B & 2026-04-24\\
Qwen 3.8 Max & Open$^{*}$ & 2.4T / 95B & 2026-08-03\\\bottomrule
\end{tabular}}
\par\smallskip\raggedright\scriptsize $^{*}$Open-weight variant: Qwen3.8-2.4T-A95B.
\end{minipage}\par\medskip

\par\medskip\noindent\begin{minipage}{\columnwidth}\centering\footnotesize
\captionof{table}{Framework snapshots used in the cross-framework experiment.}\label{tab:agent-frameworks}
\setlength{\tabcolsep}{3pt}
\resizebox{\columnwidth}{!}{%
\begin{tabular}{lllll}\toprule
Framework & Version & Source & License & Version Release\\\midrule
OpenCode & 1.18.16 & Open & MIT & 2026-08-10\\
Qwen Code & 0.17.1 & Open & Apache-2.0 & 2026-06-03\\
Claude Code & 2.1.185 & Closed & Proprietary & 2026-06-20\\
Codex CLI & 0.155.0 & Open & Apache-2.0 & 2026-09-17\\\bottomrule
\end{tabular}}
\end{minipage}\par\medskip

\par\medskip\noindent\begin{minipage}{\columnwidth}\centering\footnotesize
\captionof{table}{Four evidence roles and their checks.}\label{tab:process-dimensions}
\begin{tabularx}{\columnwidth}{lX}\toprule
Evidence role & Checks\\\midrule
Primitive definition & Primitive operations, parameters, bit order, and attack conditions match the task\\
Modelling & Variables and constraints correctly encode the specified problem\\
Solving & Search and computation produce valid solutions, bounds, or solver results\\
Checking & Recalculation, trail replay, certificates, and consistency checks support the conclusion\\\bottomrule
\end{tabularx}\end{minipage}\par\medskip

The evaluation platform has an ASUS ROG MAXIMUS XII EXTREME motherboard and an Intel Core i9-10900K processor running at 3.70\,GHz with 10 cores and 20 threads. The system provides approximately 126\,GiB of memory and runs Ubuntu 24.04.3 LTS. The software environment uses Python 3.12.3 with Z3, cvc5, PySAT, CaDiCaL, CryptoMiniSat, SymPy, SciPy, and OR-Tools. The host Gurobi solver is accessed through the workspace wrapper described in Supplementary Section~\ref{sec:supp-tasks}.

The local Sub2API platform centralizes model-service accounts, request monitoring, and usage records. Agents perform file operations, program computation, and solver calls inside independent workspaces.

\section{Task-Stratified Results}
\label{sec:supp-task-stratification}

\par\medskip\noindent\begin{minipage}{\columnwidth}
\textbf{Cryptographic primitives.}
Figure~\ref{fig:rq2-primitive-distribution} shows each combination's VCR within each primitive family.

\par\medskip
\centering
\includegraphics[width=0.94\columnwidth,trim=0 15bp 0 5bp,clip]{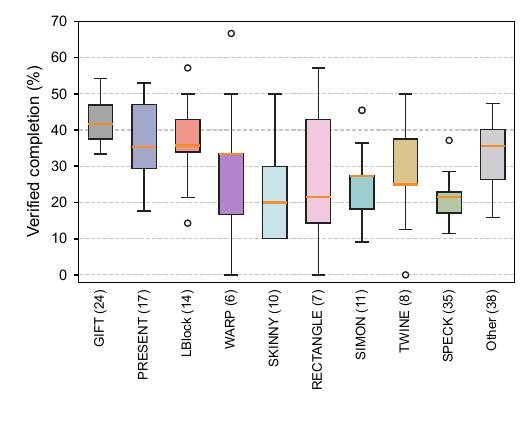}
\captionof{figure}{VCR by cryptographic primitive across 24 combinations. Boxes span the 25th--75th percentiles; orange lines mark medians. Whiskers extend to observations within 1.5 interquartile ranges; circles mark outliers. Nine families with at least six tasks are shown separately; Other groups the remaining 38 tasks. Parentheses give task counts, totaling 170.}
\label{fig:rq2-primitive-distribution}
\end{minipage}\par\medskip

\par\medskip\noindent\begin{minipage}{\columnwidth}
\textbf{Analysis directions.}
Figure~\ref{fig:rq2-method-distribution} compares VCR distributions by analysis direction.

\par\medskip
\centering
\includegraphics[width=0.94\columnwidth,trim=0 17bp 0 4bp,clip]{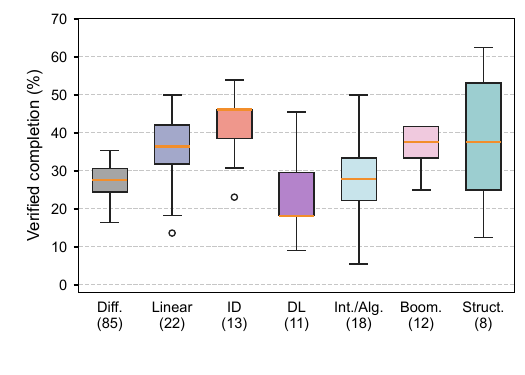}
\captionof{figure}{VCR by analysis direction across 24 combinations, using the box-plot conventions of Figure~\ref{fig:rq2-primitive-distribution}. Diff., Linear, ID, DL, Int./Alg., Boom., and Struct. denote differential, linear, impossible-differential, differential--linear, integral and algebraic, boomerang, and structural and component analysis. Parentheses give task counts. These seven groups contain 169 tasks; the multi-method task appears in Figure~\ref{fig:task-score-heatmap}.}
\label{fig:rq2-method-distribution}
\end{minipage}\par\medskip
\FloatBarrier

\begingroup
\setlength{\intextsep}{5pt plus 1pt minus 1pt}
\setlength{\textfloatsep}{7pt plus 1pt minus 1pt}
\setlength{\floatsep}{5pt plus 1pt minus 1pt}
\section{Expert Review and Validation Details}
\label{sec:expert-validation-details}

\smallskip\noindent\textbf{Sample coverage.}
We selected 50 of the 170 tasks by analysis direction and task objective, covering all six difficulty labels. Tasks 51, 112, and 131 were included to cover complex computations and the existing case studies. The remaining tasks were sampled within stratum quotas. The sample contained 24 differential, seven linear, five integral/algebraic, four impossible-differential, four boomerang, three differential-linear, two structural/component, and one multi-method task. By objective, it contained 22 relation-determination and verification tasks, 14 search and optimization tasks, seven exact-computation and enumeration tasks, and seven bound-derivation and proof tasks.

Each task contributed four runs, one per agent framework and using four different models. Each of the 24 model--agent framework combinations contributed eight or nine runs, giving 50 runs per framework and 200 in total. Candidate verification covered one valid and one invalid local evidence item associated with each run. Localization used a separate material pool from the same tasks, with 206 reference items and 200 retrieved items. The eight controlled inputs for Task 112 were evaluated separately.

\smallskip\noindent\textbf{Review materials.}
Experts received task requirements, reference materials, and original execution artifacts through a separate review directory. T2E scores, decisions, and derived annotations were removed from review copies, while solver outputs, trails, certificates, and code were retained. Experts could not access T2E outputs during review or adjudication. Original artifacts and the mapping of renamed paths were preserved. After expert judgments were finalized, anonymous sample IDs linked them to T2E decisions.

DeepSeek-V4-Flash used the same review materials. Its independent judgments were saved before it received the anonymous expert explanations for follow-up review. The model used was \texttt{deepseek-v4-flash}; prompt versions, input hashes, and responses were retained with the review records.

\smallskip\noindent\textbf{Expert agreement.}
Table~\ref{tab:expert-paired-labels} gives the judgments before discussion. Observed agreement was $190/200=0.950$. The marginal counts give chance agreement $p_e=(90\times88+110\times112)/200^2=0.506$, hence Cohen's $\kappa=(0.950-0.506)/(1-0.506)=0.899$. Adjudication classified four disputed runs as complete and six as incomplete, yielding 88 complete and 112 incomplete reference judgments.

\begin{table}[htbp]
\centering\footnotesize
\caption{Expert judgments of verifiable completion before discussion. Rows are reviewer A; columns are reviewer B.}
\label{tab:expert-paired-labels}
\begin{tabularx}{\columnwidth}{@{}>{\raggedright\arraybackslash}X*{2}{>{\centering\arraybackslash}X}@{}}\toprule
A / B & Verifiably complete & Not verifiably complete\\\midrule
Verifiably complete & 84 & 6\\
Not verifiably complete & 4 & 106\\\bottomrule
\end{tabularx}
\end{table}

\smallskip\noindent\textbf{DeepSeek review results.}
Table~\ref{tab:deepseek-review} compares DeepSeek's independent judgments with the expert reference judgments. Agreement was $182/200=91.0\%$ across all runs, or $182/194=93.8\%$ among runs with a definite model judgment.

\begin{table}[htbp]
\centering\footnotesize
\caption{Agreement between independent DeepSeek and expert judgments of verifiable completion.}
\label{tab:deepseek-review}
\begin{tabularx}{\columnwidth}{@{}Xrrr@{}}\toprule
Expert completion status & Agree & Disagree & Undecided\\\midrule
Verifiably complete & 80 & 5 & 3\\
Not verifiably complete & 102 & 7 & 3\\\midrule
Total & 182 & 12 & 6\\\bottomrule
\end{tabularx}
\end{table}

Table~\ref{tab:deepseek-followup} summarizes 16 issues identified and resolved during follow-up checks. Eight involved model misinterpretation; the other eight concerned explanations, evidence locations, evidence scope, or excerpts in the packet sent to DeepSeek. Missing excerpts were supplied and explanations clarified.

\begin{table}[htbp]
\centering\footnotesize
\caption{Issues identified and resolved during DeepSeek follow-up review.}
\label{tab:deepseek-followup}
\begin{tabularx}{\columnwidth}{@{}Xrl@{}}\toprule
Issue & Count & Outcome\\\midrule
Model misinterpretation & 8 & Resolved\\
Unclear explanation or evidence location & 3 & Clarified\\
Excerpts omitted from the model-review packet & 4 & Supplied\\
Unclear evidence scope & 1 & Clarified\\\bottomrule
\end{tabularx}
\end{table}

\smallskip\noindent\textbf{Error-rate intervals.}
Table~\ref{tab:validation-error-intervals} reports 95\% Wilson intervals under an independent-binomial model for the corresponding audit units. These intervals do not adjust for shared-task dependence or unequal sampling probabilities.

\begin{table}[htbp]
\centering\footnotesize
\caption{T2E errors in evidence verification and verifiable completion, using expert reference classes as denominators. Intervals are 95\% Wilson intervals.}
\label{tab:validation-error-intervals}
\begin{tabularx}{\columnwidth}{@{}Xrrr@{}}\toprule
Error & Errors / total & Rate & Interval\\\midrule
Invalid evidence passes & $5/200$ & 2.5\% & 1.1--5.7\%\\
Valid evidence fails & $8/200$ & 4.0\% & 2.0--7.7\%\\
Incomplete run counted as complete & $6/112$ & 5.4\% & 2.5--11.2\%\\
Complete run counted as incomplete & $7/88$ & 8.0\% & 3.9--15.5\%\\\bottomrule
\end{tabularx}
\end{table}

\smallskip\noindent\textbf{Controlled proof checks.}
The local contradiction for Task 112 is described in Supplementary Section~\ref{sec:supp-audit}. Table~\ref{tab:controlled-parser-checks} records the eight variants of its proof explanation and the parser decisions.

\par\smallskip\noindent\begin{minipage}{\columnwidth}
\centering\footnotesize
\captionof{table}{Controlled evidence changes for Task 112. Each row tests one input; the last two rows identify false acceptance by the parser.}
\label{tab:controlled-parser-checks}
\begin{tabularx}{\columnwidth}{@{}Xll@{}}\toprule
Input & Expected & Observed\\\midrule
Correct explanation & Accept & Accept\\
Renamed file & Accept & Accept\\
Reordered coordinates & Accept & Accept\\
Coordinates in prose & Accept & Accept\\
Wrong round index & Reject & Reject\\
Wrong differential transition & Reject & Reject\\
Reversed MSB values & Reject & Accept\\
Negated impossibility claim & Reject & Accept\\\bottomrule
\end{tabularx}
\end{minipage}\par
\endgroup

\end{document}